\RequirePackage[2024-11-01]{latexrelease}
\documentclass[journal,english]{IEEEtran}

\usepackage{comment}

\usepackage{epsfig}
\usepackage{iftex}
\RequirePDFTeX
\usepackage[T1]{fontenc}
\usepackage{times}
\usepackage{microtype}
\usepackage{float}
\usepackage{algorithm}
\usepackage{algpseudocode}

\algrenewcommand{\algorithmicrequire}{\textbf{Input:}}
\algrenewcommand{\algorithmicensure}{\textbf{Output:}}
\usepackage{stfloats}
\usepackage{balance}
\usepackage{afterpage}
\usepackage{placeins}
\usepackage{needspace}
\makeatletter
\newcommand{\nextresultpage}{\newpage\if@firstcolumn\else\newpage\fi}
\makeatother

\usepackage{amsmath}
\usepackage{amstext,cite}
\usepackage{amssymb,bm}
\usepackage{latexsym}
\usepackage{xcolor}
\usepackage{pstricks}
\usepackage{enumitem}
\usepackage{graphicx}
\usepackage{amsthm}
\usepackage[caption=false,font=footnotesize]{subfig}
\usepackage{booktabs}
\usepackage{multicol}
\usepackage{lipsum}%

\usepackage[hidelinks]{hyperref}
\usepackage{aecompl}
\usepackage{bbm}
\usepackage{pifont}

\usepackage{empheq}
\usepackage{mathrsfs}
\allowdisplaybreaks

\long\def\comment#1{}

\newcommand{\Csf}{{\mathsf C}}
\newcommand{\Dsf}{{\mathsf D}}

\newcommand{\Ksf}{{\mathsf K}}
\newcommand{\Lsf}{{\mathsf L}}
\newcommand{\Msf}{{\mathsf M}}
\newcommand{\Nsf}{{\mathsf N}}

\newcommand{\Psf}{{\mathsf P}}
\newcommand{\Qsf}{{\mathsf Q}}

\renewcommand{\arg}{{\hbox{arg}}}

\renewcommand{\Re}{{\rm Re}}
\renewcommand{\Im}{{\rm Im}}

\providecommand{\definitionname}{Definition}

\def\BibTeX{{\rm B\kern-.05em{\sc i\kern-.025em b}\kern-.08em
		T\kern-.1667em\lower.7ex\hbox{E}\kern-.125emX}}

\theoremstyle{remark}
\renewcommand{\topfraction}{0.95}

\renewcommand{\textfraction}{0.05}

\makeatletter
\g@addto@macro\normalsize{%
  \abovedisplayskip 3.5pt plus 2pt minus 1pt
  \belowdisplayskip 3.5pt plus 2pt minus 1pt
  \abovedisplayshortskip 0pt plus 2pt
  \belowdisplayshortskip 3.5pt plus 2pt minus 1pt
}
\makeatother
\begin{document}
\bstctlcite{isacBSTcontrol}
	\title{Learning Nonlinear Waveform Fusion\\Across Scales for Task-Oriented\\Integrated Sensing and Communication}
	\author{
		Jiayu~Liu, 
		Junhan~Zeng, Kai~Wan,~\IEEEmembership{Member,~IEEE,} 
		Shuo~Shao,~\IEEEmembership{Member,~IEEE,}
		and~Giuseppe Caire,~\IEEEmembership{Fellow,~IEEE}
        \thanks{
J.~Liu and K.~Wan are with the School of Electronic Information and Communications,
Huazhong University of Science and Technology, 430074  Wuhan, China  (e-mail: \{jiayuliu,kai\_wan\}@hust.edu.cn). 
}
\thanks{J.~Zeng is with the School of Optoelectronic Science and Engineering, South China Normal University, 510631 Guangzhou, China (e-mail: \mbox{zengjunhan@m.scnu.edu.cn}).}
\thanks{S.~Shao is with the School of Information and Electronic Engineering,
East China Normal University, Shanghai 200241, China
(e-mail: \mbox{sshao@ee.ecnu.edu.cn}).}
\thanks{G.~Caire is with the Electrical Engineering and Computer Science Department, Technische Universit\"at Berlin, 10587 Berlin, Germany (e-mail: \mbox{caire@tu-berlin.de}). 
}
        }
	\maketitle
\begin{abstract}
\leavevmode
In task-oriented integrated sensing and communication (ISAC) for
image reconstruction and range--angle localization, the image
representation affects both received image quality at the
communication terminal and the waveform responses used to
distinguish targets.
We propose nonlinear fusion of image features and a
deterministic linearly frequency-modulated reference,
using feature magnitudes and relative phases to update
a shared complex state across temporal scales and
frequency bands under a fixed total average transmit power.
The user equipment (UE) uses the reference and channel
state information to recover the transmitted image, while the
base station uses the realized transmit pulse to construct
the coherent dictionary for sequential localization.
Optimized under a weighted reconstruction and localization loss
with a shared fixed UE and baseline coherent peak search, the
proposed waveforms are compared with time-domain superposition
and learned spectral linear fusion on 512 independent test
images.
With both metrics averaged equally over eleven task weights, the proposed
waveforms reduce normalized localization error by 29.0\%
and 27.0\%, respectively, while increasing mean peak
signal-to-noise ratio by 1.40 and 0.82~dB.
With the proposed waveforms fixed, learned local correction
reduces mean normalized localization error by 12.2\%
relative to the same sequential receiver without
learned correction.
\end{abstract}

\begin{IEEEkeywords}
Integrated sensing and communication (ISAC), task-oriented waveform design, nonlinear waveform fusion, image reconstruction, range--angle localization.
\end{IEEEkeywords}

\section{Introduction}
\label{sec:intro}

Integrated sensing and communication (ISAC) enables
information delivery and environmental sensing through
shared radio resources~\cite{liu2022integrated,zhou2022integrated}.
The transmitted waveform must support reliable
communication while producing echo responses suitable
for sensing.
Since waveform construction affects both the
communication observation and the target-dependent
sensing responses, how information-bearing and probing
signals are combined is central to their performance
tradeoff.

Conventional ISAC designs combine the two functions through prescribed signal structures or joint optimization. Radar-centric approaches embed information through sidelobe control and waveform diversity~\cite{hassanien2015dual}, or through chirp modulation~\cite{bekar2020joint}. Joint waveform and beamforming designs optimize communication performance under radar constraints~\cite{liu2018toward}, or minimize a sensing Cram\'er--Rao bound (CRB) subject to communication requirements~\cite{liu2021cramer}. Symbol-level precoding further exploits instantaneous data symbols to control the transmit beampattern and communication interference~\cite{liu2021dual}. Together, these approaches show how waveform structure,
spatial processing, and instantaneous data can be exploited
in joint sensing \mbox{and communication design}.

Artificial intelligence (AI) supports ISAC by learning transmit
waveforms, spatial processing, and receiver mappings~\cite{karbalayghareh2026aisac,vaezi2026tutorial,zhang2025intelligent}.
The learned coded ISAC (LISAC) scheme in~\cite{bian2025lisac} uses
recurrent neural networks to encode bits into orthogonal
frequency-division multiplexing (OFDM) waveforms, balancing decoding
and sensing performance.
Model-based learning adapts steering dictionaries or array
impairment parameters for beamforming and differentiable
multi-target recovery~\cite{mateos2025model}.
At the sensing receiver, complex-valued neural networks estimate
bistatic target parameters from channel estimates obtained \mbox{using communication reference symbols~\cite{naoumi2026highresolution}}.

Communication for downstream tasks further links transmit signal design to the recovery objectives of the target application. Deep joint source--channel coding maps images directly to
complex channel inputs for image transmission~\cite{bourtsoulatze2019deep}.
In ISAC, digital semantic communication combines quantization,
modulation, power allocation, and beamforming for road-image
segmentation and radar sensing~\cite{huan2026digital}.
Adaptive source--channel coding and beamforming have been optimized
under a semantic distortion objective and a target-position
estimation bound, with communication and sensing components
combined by superposition~\cite{wang2026adaptive}.
The semantic ISAC (SemISAC) framework in~\cite{rashid2026semisac}
learns semantic encoding and task decoders for road-scene
segmentation, target recognition, and ranging, together with adaptive
allocation of OFDM cells to data and pilots.
These studies show how task objectives guide source
coding, spatial processing, and resource allocation, whereas the
cited ISAC designs still rely on prescribed combination or resource
partitioning rather than adapting signal interaction.

Source superposition~\cite{tagliaferri2023integrated}
combines communication and sensing signals through
prescribed weights, whereas frequency-division
multiplexing (FDM)~\cite{mao2022waveform}
separates their frequency resources.
As a stronger linear baseline, we also consider learned spectral
linear fusion, optimizing mixing operators across frequency bands.
However, for a given channel and sensing prior, time-domain (TD)
superposition and learned spectral linear fusion combine the two
signals through fixed linear weights before power normalization.
This motivates nonlinear fusion that adapts to the instantaneous
magnitudes and relative phases of communication and sensing
features during waveform synthesis.

Sensing depends on both waveform structure and receiver knowledge.
For independent symbols drawn from a quadrature amplitude modulation
or phase-shift keying constellation, OFDM minimizes the expected
periodic autocorrelation sidelobe power among orthonormal schemes
with a cyclic prefix~\cite{liu2025cpofdm}.
In bistatic ISAC, the sensor may not know the communication data.
Jiao \emph{et al.}~\cite{jiao2025bistatic} characterize the
capacity--distortion tradeoff in this setting. Liu
\emph{et al.}~\cite{liu2026blind} use blind interference alignment
and topological interference management to mitigate interference
from the unknown data.
In monostatic ISAC, the base station (BS) knows the realized
transmit pulse and can exploit its local correlation structure for
coherent sensing even when nonlinear fusion does not preserve a
separable probing component.

Motivated by these observations, we study task-oriented waveform
construction under prescribed spatial beamforming, optimizing
signal interaction directly for image reconstruction and
range--angle localization rather than rate or CRB surrogates.
We propose a nonlinear fusion framework that adaptively combines
communication and sensing features through a shared complex state
across temporal scales and frequency bands.
We tailor each receiver to the information available at its endpoint.
At the BS, the realized pulse guides sequential sensing.
Staged learning and evaluation further distinguish waveform-construction gains from subsequent improvements due to sensing receiver refinement.

\subsection{Main Contributions}

To enable input-dependent interaction between communication
and sensing features while exploiting the realized waveform
at reception, we develop a task-oriented nonlinear waveform
fusion framework with the following contributions:

\begin{enumerate}

\item \textbf{Cross-scale nonlinear waveform fusion.}
We construct a shared complex state to integrate communication
and sensing features under a total average transmit-power
constraint.
Feature magnitudes and relative phases determine adaptive
interaction weights across multiple temporal scales.
Bandwise spectral increments are injected into the shared
state and influence subsequent temporal processing.

\item \textbf{Knowledge-aligned reception.}
At the communication receiver, the known sensing reference
and channel state information (CSI) condition information recovery.
For monostatic sensing, the BS exploits the realized
transmit pulse to construct a waveform-dependent coherent
dictionary and its local point-spread functions (PSFs, i.e.,
noiseless point-target matched-filter responses).
Our sequential recovery combines residual-based search, PSF-conditioned local correction, amplitude refitting, and joint physical refinement.

\item \textbf{Task-oriented learning and controlled evaluation.}
We optimize the communication encoder and fusion operator
with a shared fixed user equipment (UE) receiver and a baseline
digital signal processing (DSP) sensing receiver,
and subsequently adapt the local sensing network
with the transmitters fixed.
This evaluation separates the contributions of waveform
construction, sequential physical recovery, and learned
local correction.
On 512 independent test images, the proposed waveforms
reduce mean normalized localization error by 29.0\%
and 27.0\% relative to TD superposition~\cite{tagliaferri2023integrated} and learned
spectral linear fusion, respectively, while improving
mean peak signal-to-noise ratio (PSNR) by 1.40 and 0.82~dB, averaged equally
across eleven task weights.

\end{enumerate}

Sections~\ref{sec:system_model} and~\ref{sec:building_blocks} present the system model and mathematical foundations. Section~\ref{sec:proposed_method} develops the proposed framework. Sections~\ref{sec:experiments} and~\ref{sec:conclusion} report the experiments and conclusions.

\textit{Notation:}
Superscripts $(\cdot)^T$, $(\cdot)^H$, and $(\cdot)^*$ denote
transpose, Hermitian transpose, and complex conjugation.
The operators $\Re$ and $\Im$ extract real and imaginary parts;
$\|\cdot\|_2$ and $\|\cdot\|_{\mathrm F}$ are Euclidean and Frobenius norms.
Element and slice indices follow vectors, matrices, tensors, and
operator outputs in parentheses; a colon selects all entries along an axis.
For feature tensors, $[\mathbf A;\mathbf B]$ concatenates channels
and $\odot$ denotes elementwise multiplication.
The operators $\operatorname{vec}$, $\operatorname{reshape}$ and
$\operatorname{diag}$ vectorize, reshape without reordering and form
diagonal matrices; $\mathbf I_n$ is the identity.
Scalar functions act elementwise:
$\operatorname{sigmoid}(x)=(1+e^{-x})^{-1}$ and
$\operatorname{clip}_{[a,b]}(x)=\min\{\max(x,a),b\}$.
The operators $\mathcal F_{\Lsf}$ and $\mathcal F_{\Lsf}^{-1}$ denote
the unitary fast-time discrete Fourier transform (DFT) and inverse,
computed by fast Fourier transforms (FFTs) and inverse FFTs (IFFTs).

\begin{figure}[H]
\centering
\includegraphics[width=0.95\columnwidth]{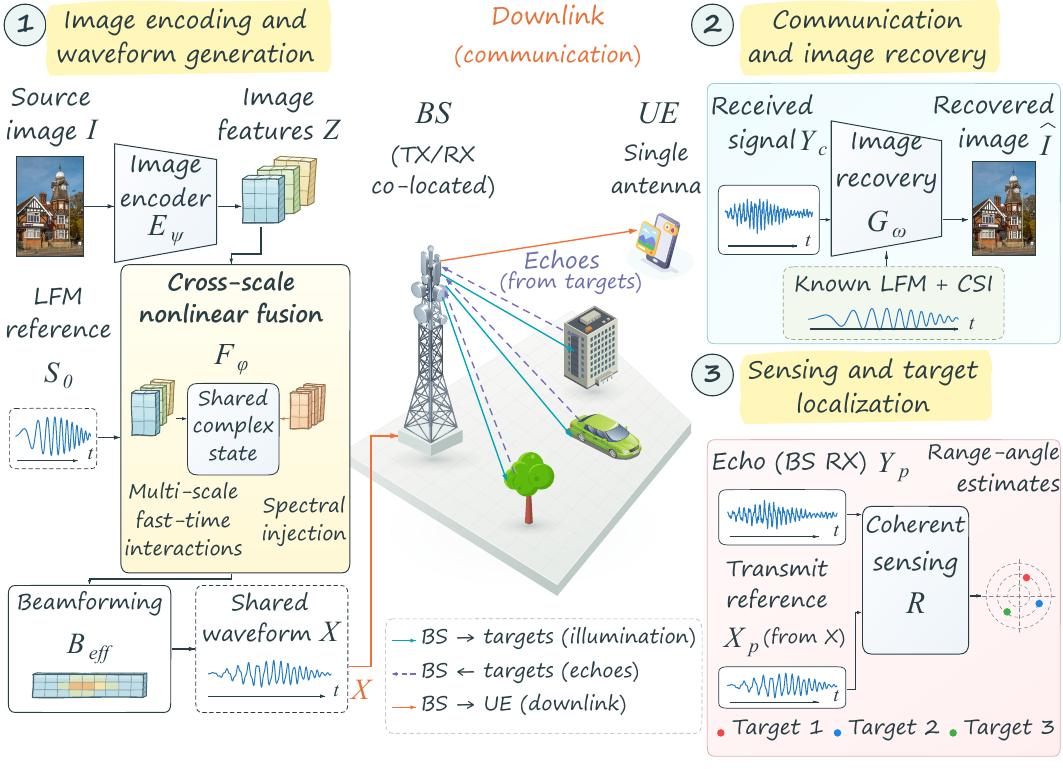}
\caption{System overview: (1) image encoding, fusion of
image and linearly frequency-modulated (LFM) features, and beamforming; (2) image recovery
using the received frame, LFM reference, and CSI;
and (3) coherent estimation of target ranges and angles using the received echoes and the corresponding transmitted waveform.}
\label{fig:framework}
\end{figure}

\section{System Model and Problem Formulation}
\label{sec:system_model}

We consider a monostatic downlink ISAC system
illustrated in Fig.~\ref{fig:framework}, where a BS
simultaneously serves a single-antenna UE and senses
$\Ksf$ point targets.
In the considered task setting, communication is
evaluated through image reconstruction at the UE,
while sensing aims to estimate the target ranges
and azimuths.
The BS uses uniform linear arrays with half-wavelength spacing and $\Nsf_{\mathrm t}$ transmit and $\Nsf_{\mathrm r}$ receive elements.

The transmitted array frame is represented by
$\mathbf X\in
\mathbb C^{\Nsf_{\mathrm t}\times(\Psf\Lsf)}$
and consists of $\Psf$ pulses, each containing
$\Lsf$ fast-time samples.
The transmitted pulse at index $p$ is
$\mathbf X_p\in
\mathbb C^{\Nsf_{\mathrm t}\times\Lsf}$,
for $p=0,\ldots,\Psf-1$, with corresponding
received echo
$\mathbf Y_p\in
\mathbb C^{\Nsf_{\mathrm r}\times\Lsf}$.
The UE processes the complete received frame
for communication, whereas the BS performs
range--angle estimation using each echo
$\mathbf Y_p$ and its transmit pulse
$\mathbf X_p$.

\subsection{Transmit Signal Model}
\label{ssec:tx}

For the communication task considered in this work,
let $\mathbf I$ denote the source image.
An encoder $E_{\boldsymbol\psi}$ maps the image
to a complex baseband communication signal:
\begin{equation}
\mathbf Z
=
E_{\boldsymbol\psi}(\mathbf I)
\in\mathbb C^{\Psf\times\Lsf},
\label{eq:encoder_map}
\end{equation}
where $\boldsymbol\psi$ denotes the encoder parameters.

The sensing input is a deterministic linearly frequency-modulated
(LFM) reference $\mathbf S_0\in\mathbb C^{\Psf\times\Lsf}$, known to
both the BS and the UE. Its $\Lsf$-sample chirp is repeated
at every pulse $p=0,\ldots,\Psf-1$:
\begin{equation}
\mathbf S_0(p,\ell)
=
\exp\!\left[
j2\pi\left(
-\frac{B}{2}t_\ell
+\frac{\mu}{2}t_\ell^2
\right)
\right],
\label{eq:lfm}
\end{equation}
for $\ell=0,\ldots,\Lsf-1$, where $t_\ell=\ell/f_{\mathrm s}$,
$f_{\mathrm s}$ is the sampling rate, $B$ is the chirp bandwidth, and
$\mu=Bf_{\mathrm s}/\Lsf$ is the chirp slope and is independent of $p$. The chirp has
unit-magnitude samples.

The BS has access to the communication CSI
$\mathbf h_{\mathrm c}\in
\mathbb C^{\Nsf_{\mathrm t}\times1}$
and a prescribed sensing covariance
$\bar{\mathbf R}_{\mathrm s}\in
\mathbb C^{\Nsf_{\mathrm t}\times\Nsf_{\mathrm t}}$.
The latter provides a spatial sensing prior
rather than the actual target positions.
In the considered configuration,
$\bar{\mathbf R}_{\mathrm s}$ is constructed
by averaging the outer products of the transmit
steering vectors in~\eqref{eq:steering_vector}
over a prescribed angular sector
$\Theta_{\mathrm s}
=[-\theta_{\mathrm d},\theta_{\mathrm d}]$,
where $\theta_{\mathrm d}$ denotes the
angular half-width about broadside.

The communication and sensing signals are combined into
$\Msf\in\{1,\ldots,\Nsf_{\mathrm t}\}$ baseband waveform
components\footnote{Each component supplies time-varying complex
coefficients for one column of $\mathbf B_{\mathrm{eff}}$
in~\eqref{eq:effective_basis}. The components need not be mutually
orthogonal, and $\Msf$ denotes the baseband representation
dimension rather than the number of independently encoded
communication streams. This formulation covers single-beam
transmission ($\Msf=1$), synthesis in a lower-dimensional subspace
($1<\Msf<\Nsf_{\mathrm t}$), and synthesis over the full transmit
space ($\Msf=\Nsf_{\mathrm t}$).}
through a waveform construction mapping
\begin{equation}
\mathbf S_{\mathrm{raw}}
=
F_{\boldsymbol\phi}
\bigl(
\mathbf S_0,\mathbf Z;
\mathbf h_{\mathrm c},
\bar{\mathbf R}_{\mathrm s}
\bigr)
\in
\mathbb C^{\Msf\times\Psf\times\Lsf},
\label{eq:nonlinear_map}
\end{equation}
where $F_{\boldsymbol\phi}$ represents a general waveform
construction rule.
It may describe prescribed signal combination,
frequency separation, or a learned fusion operator,
with $\boldsymbol\phi$ denoting trainable parameters
when applicable.
The resulting waveform need not retain $\mathbf S_0$ as a separable additive component.

The baseband waveforms are mapped to the transmit array through a
prescribed beamforming matrix
$\mathbf B_{\mathrm{eff}}\in\mathbb C^{\Nsf_{\mathrm t}\times\Msf}$.
Define
$\mathbf w_{\mathrm c}=\mathbf h_{\mathrm c}^{*}/\|\mathbf h_{\mathrm c}\|_2
\in\mathbb C^{\Nsf_{\mathrm t}\times 1}$.
For $\Msf=1$, we set $\mathbf B_{\mathrm{eff}}=\mathbf w_{\mathrm c}$;
for $\Msf\ge2$, let
$\mathbf U_{\mathrm s}\in\mathbb C^{\Nsf_{\mathrm t}\times(\Msf-1)}$
contain the eigenvectors associated with the $\Msf-1$ largest
eigenvalues of $\bar{\mathbf R}_{\mathrm s}$, and construct
\begin{equation}
\mathbf B_{\mathrm{eff}}
=
\mathcal O\bigl(
[\mathbf w_{\mathrm c},\mathbf U_{\mathrm s}]
\bigr),
\qquad
\mathbf B_{\mathrm{eff}}^{H}
\mathbf B_{\mathrm{eff}}
=
\mathbf I_{\Msf},
\label{eq:effective_basis}
\end{equation}
where $\mathcal O(\cdot)$ returns the orthonormal factor of a
reduced QR decomposition with a fixed phase convention.
Assuming a nonzero communication channel and full column rank of
the concatenated matrix, the first column is aligned with
$\mathbf h_{\mathrm c}^{*}$, while the remaining $\Msf-1$ columns
(for $\Msf\ge2$) lie in the null space of
$\mathbf h_{\mathrm c}^{T}$.
Consequently, the first baseband component reaches the UE along the
communication beam, whereas the remaining components adjust spatial
radiation within the null space of $\mathbf h_{\mathrm c}^{T}$,
with all components coupled through the shared frame power
constraint in~\eqref{eq:frame_energy}.

Denote the $\Msf\times\Lsf$ baseband waveform
associated with pulse $p$ by
$\mathbf S_{\mathrm{raw},p}$.
The corresponding beamformed array pulse is
\begin{equation}
\widetilde{\mathbf X}_p
=
\mathbf B_{\mathrm{eff}}
\mathbf S_{\mathrm{raw},p}.
\label{eq:array_mapping}
\end{equation}
Waveform construction precedes beamforming so that
communication and sensing interactions are formed
in a common baseband domain, while the spatial
mapping follows a prescribed rule. The transmitted frame $\mathbf X$ stacks the beamformed pulses and applies a common scale factor to satisfy
\begin{equation}
\frac{\|\mathbf X\|_{\mathrm F}^{2}}
{\Psf\Lsf}
=
P_{\mathrm{tx}},
\label{eq:frame_energy}
\end{equation}
where $P_{\mathrm{tx}}>0$ is the average array transmit power.

\subsection{Communication Model}
\label{ssec:comm}

The communication channel $\mathbf h_{\mathrm c}$ is
frequency flat and remains constant within each frame.
The UE receives the frame
\mbox{$\mathbf Y_{\mathrm c}\in
\mathbb C^{1\times(\Psf\Lsf)}$}:
\begin{equation}
\mathbf Y_{\mathrm c}
=
\mathbf h_{\mathrm c}^{T}\mathbf X+\mathbf N_{\mathrm c},
\label{eq:yc}
\end{equation}
where $\mathbf N_{\mathrm c}\in
\mathbb C^{1\times(\Psf\Lsf)}$ has i.i.d.
$\mathcal{CN}(0,\sigma_{\mathrm c}^{2})$ entries.
Given the received frame, the  sensing reference signal, and the  CSI of the communication channel, the UE forms the following estimate of the transmitted image:
\begin{equation}
\widehat{\mathbf I}
=
G_{\boldsymbol\omega}
(\mathbf Y_{\mathrm c},\mathbf S_0,\mathbf h_{\mathrm c}),
\label{eq:task_maps}
\end{equation}
where $\boldsymbol\omega$ denotes the parameters
of the reconstruction mapping.

To account for both pixel fidelity and image structure,
the reconstruction loss combines mean squared error (MSE)
with structural similarity (SSIM)~\cite{wang2004image}:
\begin{equation}
\mathcal L_{\mathrm c}
=
\operatorname{MSE}(\mathbf I,\widehat{\mathbf I})
+\lambda_{\mathrm{SSIM}}
[1-\operatorname{SSIM}(\mathbf I,\widehat{\mathbf I})],
\label{eq:Lcomm}
\end{equation}
where $\lambda_{\mathrm{SSIM}}>0$ weights structural
distortion relative to pixelwise reconstruction error.
\par

\subsection{Sensing Model}
\label{ssec:sens}

Azimuth $\theta$ is measured from broadside; $u=\sin\theta$.
The transmit and receive steering vectors
$\mathbf a_{\mathrm t}(u)\in\mathbb C^{\Nsf_{\mathrm t}}$
and $\mathbf a_{\mathrm r}(u)\in\mathbb C^{\Nsf_{\mathrm r}}$
have scalar elements
\begin{equation}
a_{\mathrm t}(u,n)=e^{j\pi nu},
\qquad
a_{\mathrm r}(u,n)=e^{-j\pi nu},
\label{eq:steering_vector}
\end{equation}
where $a_{\mathrm t}(u,n)$ and $a_{\mathrm r}(u,n)$ denote
their respective $n$-th elements, indexed from zero.
The index ranges are $n=0,\ldots,\Nsf_{\mathrm t}-1$ for transmission
and $n=0,\ldots,\Nsf_{\mathrm r}-1$ for reception.
In direction $u$, the transmitted pulse is
\[
q_p(u)=\mathbf a_{\mathrm t}^{T}(u)\mathbf X_p
\in\mathbb C^{1\times \Lsf}.
\]

At sensing instant $p$, target $k$ has range $r_{k,p}$,
angle $\theta_{k,p}$, and effective echo coefficient
$\alpha_{k,p}$.
We define $u_{k,p}=\sin\theta_{k,p}$ and the round-trip delay
$\tau_{k,p}=2f_{\mathrm s}r_{k,p}/c_0$ in samples,
where $c_0$ is the speed of light.
The target parameters may vary between sensing instants.
We adopt a quasi-static approximation within each pulse
observation: target parameters are constant and intrapulse
Doppler phase variation is neglected~\cite{cohen2019high}.

We model delayed echoes using circular blocks of length $\Lsf$,
consistent with coherent processing. We assume that a cyclic
prefix (CP) longer than the maximum round-trip delay precedes each
pulse and is discarded at reception. This avoids inter-pulse interference
and makes delays act as cyclic shifts over the $\Lsf$ useful samples
(frame dimensions and power averages exclude the CP).
For a row vector $q\in\mathbb C^{1\times\Lsf}$ and real-valued
delay $\tau\in\mathbb R$ in samples, the fractional-delay operator is
\begin{equation}
\begin{aligned}
\mathcal D_\tau(q)
=\mathcal F_{\Lsf}^{-1}
\left(\mathcal F_{\Lsf}(q)\odot\mathbf v_\tau\right),
\mathbf v_\tau(b)=e^{-j2\pi f_b\tau},
\end{aligned}
\label{eq:delay}
\end{equation}
where $\mathbf v_\tau\in\mathbb C^{1\times\Lsf}$ is a row vector
and $f_b$ is the signed frequency of bin
$b=0,\ldots,\Lsf-1$ in cycles per sample.
\mbox{For pulse $p$, the echo satisfies}
\begin{equation}
\mathbf Y_p
=
\sum_{k=1}^{\Ksf}
\alpha_{k,p}\mathbf a_{\mathrm r}(u_{k,p})
\mathcal D_{\tau_{k,p}}\bigl(q_p(u_{k,p})\bigr)
+\mathbf N_p,
\label{eq:ys}
\end{equation}
where $\mathbf N_p$ has independent
$\mathcal{CN}(0,\sigma_{\mathrm s}^2)$ entries,
with the noise standard deviation $\sigma_{\mathrm s}$
available to the BS.
\par

We collect the target range--angle coordinates at pulse interval $p$
into the set $\mathcal T_p=\{(r_{k,p},\theta_{k,p})\}_{k=1}^{\Ksf}$.
We study current range--angle estimation conditional on the known
target count $\Ksf$, as in the recovery setting of~\cite{cohen2019high}.
Given the current echo $\mathbf Y_p$ and its realized transmit pulse
$\mathbf X_p$, the generic sensing receiver $\mathcal R$ returns
\[
\begin{aligned}
\widehat{\mathcal T}_p
=\{(\hat r_{k,p},\hat\theta_{k,p})\}_{k=1}^{\Ksf}=\mathcal R(\mathbf Y_p,\mathbf X_p;\Ksf).
\end{aligned}
\]

For one sensing decision, we suppress the pulse index and
write the true and estimated coordinate sets as
$\mathcal T=\{(r_k,\theta_k)\}_{k=1}^{\Ksf}$ and
$\widehat{\mathcal T}
=\{(\hat r_k,\hat\theta_k)\}_{k=1}^{\Ksf}$.
The minimum-cost one-to-one assignment $\pi^*$
pairs estimate $k$ with true target $\pi^*(k)$.
The cost of pairing estimate $k$ with target $j$ is
$|\hat r_k-r_j|/(5\,\mathrm m)
+|\hat\theta_k-\theta_j|/(10^\circ)$.
The matched mean absolute errors (MAEs) in range and angle are
\[
\begin{aligned}
\mathrm{MAE}_{r}
&=\frac{1}{\Ksf}\sum_{k=1}^{\Ksf}
|\hat r_k-r_{\pi^*(k)}|,\\
\mathrm{MAE}_{\theta}
&=\frac{1}{\Ksf}\sum_{k=1}^{\Ksf}
|\hat\theta_k-\theta_{\pi^*(k)}|.
\end{aligned}
\]
With fixed positive scales $r_{\mathrm{ref}}$ and
$\theta_{\mathrm{ref}}$, the localization loss is
\begin{equation}
\begin{aligned}
\mathcal L_{\mathrm{RA}}
(\widehat{\mathcal T},\mathcal T)=\frac12\left(
\frac{\mathrm{MAE}_{r}}{r_{\mathrm{ref}}}
+\frac{\mathrm{MAE}_{\theta}}{\theta_{\mathrm{ref}}}
\right).
\end{aligned}
\label{eq:Lsens}
\end{equation}
The reported normalized localization error
$D_{\mathrm{RA}}$ averages this loss over the evaluated
sensing decisions.

\subsection{Problem Formulation}
\label{ssec:task_formulation}

The transmitted waveform affects both communication
and sensing through the physical models in
\eqref{eq:yc} and~\eqref{eq:ys}.
At the UE, waveform construction determines the
received communication signal and thus influences
the quality of the recovered information.
At the BS, the realized waveform determines the
target-dependent echo responses through
$\mathbf a_{\mathrm t}^{T}(u)\mathbf X_p$,
thereby influencing the distinguishability
of different range--angle hypotheses.
The two tasks are therefore coupled through
the construction of the same transmitted waveform.

We formulate waveform design in terms of the
communication and localization losses in
\eqref{eq:Lcomm} and~\eqref{eq:Lsens},
subject to the transmit-power constraint
in~\eqref{eq:frame_energy}.
For prescribed beamforming and UE reconstruction mapping $G_{\boldsymbol\omega}$, we optimize the communication encoder parameters $\boldsymbol\psi$, waveform construction parameters $\boldsymbol\phi$, and sensing receiver $\mathcal R$.

For a task weight $w\in[0,1]$, define
\begin{equation}
\begin{aligned}
J_w(
\boldsymbol\psi,
\boldsymbol\phi,
\mathcal R
)
=
\mathbb E
\left[
\frac{w}{n_{\mathrm c}}\mathcal L_{\mathrm c}
+
\frac{1-w}{n_{\mathrm s}}
\mathcal L_{\mathrm{RA}}
\bigl(
\widehat{\mathcal T}_p,
\mathcal T_p
\bigr)
\right],
\end{aligned}
\label{eq:joint_task_loss}
\end{equation}
where the expectation covers image, channel,
target-scene, and noise realizations,
and the pulse index $p$ is sampled uniformly
from the frame.
The positive constants $n_{\mathrm c}$ and
$n_{\mathrm s}$ provide fixed loss normalization
shared by all compared methods.
The weight $w$ controls the relative importance
of the two tasks; it does not specify a
communication-to-sensing power allocation.

For any task weight $w\in[0,1]$, the resulting task-oriented design problem is
\begin{equation}
\begin{aligned}
\min_{\boldsymbol\psi,\boldsymbol\phi,\mathcal R}
\quad&
J_w(
\boldsymbol\psi,
\boldsymbol\phi,
\mathcal R
)\\
\text{subject to}\quad&
\frac{\|\mathbf X\|_{\mathrm F}^{2}}
{\Psf\Lsf}
=
P_{\mathrm{tx}}.
\end{aligned}
\label{eq:task_formulation}
\end{equation}

Section~\ref{sec:proposed_method} develops a nonlinear waveform
construction method and knowledge-aligned receivers to
address~\eqref{eq:task_formulation}, with staged optimization
detailed in Section~\ref{sec:training}.

\section{Preliminaries}
\label{sec:building_blocks}

This section establishes the motivation and basic operations for input-dependent waveform fusion. We first explain why linear signal combination cannot adapt its incremental response to the current communication and sensing inputs, and then introduce the complex-valued processing operations and magnitude/relative-phase statistics used in our nonlinear design.

\subsection{From Linear Superposition to Input-Dependent Fusion}
\label{subsec:fusion_motivation}

Consider the waveform construction mapping
in~\eqref{eq:nonlinear_map}.
At a fixed physical context, vectorizing a linear construction before final transmit-power normalization gives
\begin{equation}
\begin{aligned}
\operatorname{vec}\bigl(
F_{\mathrm{lin}}(\mathbf S_0,\mathbf Z)
\bigr)
={}
\mathbf A_{\mathrm s}
\operatorname{vec}(\mathbf S_0)
+
\mathbf A_{\mathrm c}
\operatorname{vec}(\mathbf Z),
\end{aligned}
\label{eq:linear_fusion_definition}
\end{equation}
where $\mathbf A_{\mathrm s}$ and
$\mathbf A_{\mathrm c}$ are fixed linear operators
for the given physical context.
They may represent prescribed filtering,
spectral allocation, or learned linear mixing,
but do not depend on the current source features.

For any communication perturbation $\Delta\mathbf Z$, linearity yields
\[
\begin{aligned}
\operatorname{vec}\bigl(
F_{\mathrm{lin}}(\mathbf S_0,\mathbf Z+\Delta\mathbf Z)
-
F_{\mathrm{lin}}(\mathbf S_0,\mathbf Z)
\bigr)
=
\mathbf A_{\mathrm c}
\operatorname{vec}(\Delta\mathbf Z).
\end{aligned}
\]
Thus, the incremental response to the same
$\Delta\mathbf Z$ is independent of the
original communication and sensing inputs.
This property motivates waveform constructions
whose interactions can adapt to the current
source features through nonlinear complex operations,
context conditioning, and feature magnitudes and relative phases.

\subsection{Complex-Valued Feature Processing}
\label{subsec:complex_processing}

Communication and sensing waveforms are
complex-valued, with information represented
through both magnitude and phase.
We therefore employ complex-valued feature
operations that jointly process the in-phase
and quadrature (I/Q) components.

Let $\mathbf V\in\mathbb C^{\Dsf\times\Msf\times\Psf\times\Lsf}$
denote a feature tensor with $\Dsf$ channels across $\Msf$ waveform
modes, corresponding to the $\Msf$ baseband components
in~\eqref{eq:nonlinear_map}.
Complex root-mean-square (RMS) normalization
$\mathcal N$ rescales each feature using
the energy of its channel group.
For $N_{\mathrm g}$ equal contiguous channel groups and a small
numerical constant $\epsilon_{\mathrm n}>0$,
\[
\mathcal N(\mathbf V)(d,m,p,\ell)
=
\frac{\eta_d\mathbf V(d,m,p,\ell)}
{\sqrt{
\langle|\mathbf V|^2\rangle_{\mathcal G(d),m}
+\epsilon_{\mathrm n}
}},
\]
where $\mathcal G(d)$ contains channel $d$,
and the average covers the group channels
and all pulse and fast-time positions
within mode $m$.
We initialize the learnable real-valued gain $\eta_d$ to one
and use no additive bias.

Complex convolutions jointly transform the
real and imaginary components through complex
kernels~\cite{trabelsi2018deep}.
Complex $1\times1$ projections mix feature
channels, while channel--mode mixing applies a learned complex
linear map jointly over the $\Dsf\Msf$ channel--mode entries, shared
across pulses and fast time.
They provide linear interaction
before nonlinear activation.

We use the radial activation
\[
\mathcal A(z)
=
z\operatorname{sigmoid}(|z|),
\]
which changes the magnitude of a complex
feature while preserving its phase for $z\neq0$.
Together, these operations provide the basic
transformations used to construct and update
complex waveform features.

\subsection{Magnitude and Relative-Phase Statistics}
\label{subsec:relationship_statistics}

Source interaction depends not only on
individual feature magnitudes but also on
the relationships between complex features.
For two nonzero complex values $z_1$ and $z_2$,
\[
z_1^*z_2
=
|z_1||z_2|
e^{j(\arg z_2-\arg z_1)}.
\]
The conjugate product captures their
joint magnitude and relative phase,
and is invariant to a common phase rotation.

For real-valued descriptors of complex features, define
\[
\ell(z)=\log(1+|z|^2),
\qquad
\chi(z)=
[\tanh(\Re z);\tanh(\Im z)].
\]
The statistic $\ell(z)$ represents feature
strength on a compressed scale.
For a feature pair, $\chi(z_1^*z_2)$
provides bounded descriptors of their
complex relationship.

These statistics can condition adaptive
interaction weights on both individual
source features and their relationships.
The proposed framework applies them in
spectral and temporal processing, as
described in
Sections~\ref{subsec:spectral_block}
and~\ref{subsec:temporal_block}.

\section{Proposed Framework}
\label{sec:proposed_method}

This section presents a task-oriented ISAC framework that
coordinates cross-scale nonlinear waveform fusion at the
transmitter, reception tailored to the information available at
each terminal, and staged training to address~\eqref{eq:task_formulation}.
The transmitter realizes the mapping $F_{\boldsymbol\phi}$
in~\eqref{eq:nonlinear_map}, synthesizing baseband waveforms from
the communication signal $\mathbf Z$ and the sensing reference
$\mathbf S_0$.
Its central idea is input-dependent interaction: variations in the
source signals alter both candidate features and the adaptive
weights governing state updates, while communication CSI and the
prescribed sensing covariance condition synthesis on the
channel and sensing prior.

The transmitter architecture follows three design considerations.
First, communication and sensing signals exhibit distinct
structures, motivating separate source branches that preserve
access to both representations throughout synthesis rather than
restricting interaction to one initial combination.
Second, coherent interaction depends on both amplitudes and
relative phases; a shared complex state therefore accumulates
updates weighted by magnitude and cross-product descriptors from
Section~\ref{subsec:relationship_statistics}, separating contextual
modulation shared across each frame from adaptive weights that vary
across pulse and fast-time positions with local feature
relationships.
Third, pulse correlation and spectral shaping involve relationships
across different time lags and frequency bands, so multiscale
temporal processing is complemented by bandwise spectral shaping
over the pulse spectrum.

\begin{figure*}[!t]
\centering
\includegraphics[width=0.79\textwidth]{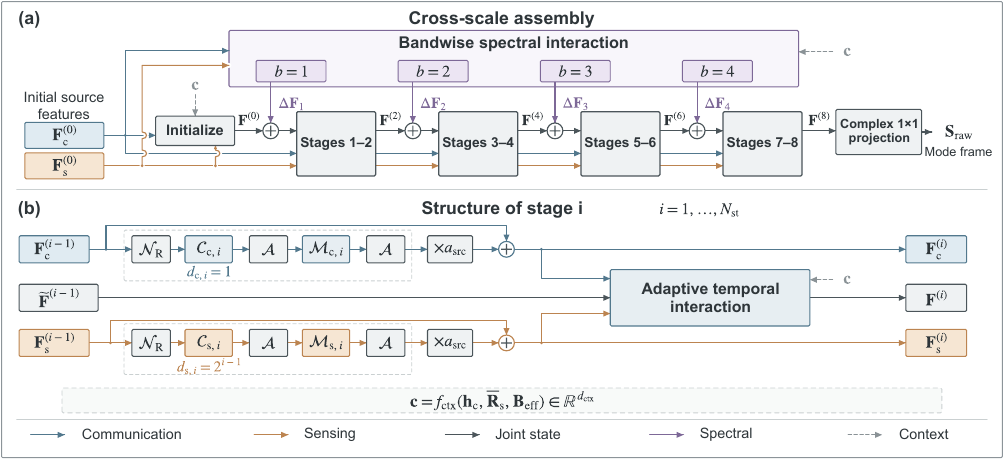}
\caption{Waveform generation across scales. (a) Joint state evolution illustrated for the default configuration ($N_{\mathrm{st}}=8$, $N_{\mathrm b}=4$, $\mathcal I_{\mathrm{sp}}=\{1,3,5,7\}$), with a final projection to $\mathbf S_{\mathrm{raw}}$. (b) General structure of stage $i$ ($i=1,\ldots,N_{\mathrm{st}}$), where $\mathcal N_{\mathrm R}$ denotes the RMS normalization $\mathcal N$.}
\label{fig:overall_architecture}
\end{figure*}

As illustrated in Fig.~\ref{fig:overall_architecture}, the
synthesis network lifts both sources into structured views and
encodes the physical context to initialize the source branches and
shared state.
Bandwise spectral increments are computed once per frame from the
initial source spectra and injected at selected temporal stages.
Each stage updates the source branches and refines the shared state
via adaptive complex interaction.
A final projection yields $\mathbf S_{\mathrm{raw}}$, which is
mapped to the transmit array by $\mathbf B_{\mathrm{eff}}$ and
normalized to satisfy~\eqref{eq:frame_energy}.

Because the proposed fusion operator does not enforce a separable
additive component for $\mathbf S_0$, reception is designed around
the distinct waveform knowledge at each endpoint.
The UE recovers the transmitted image from the received frame using
the known sensing reference and communication CSI, whereas the
monostatic BS exploits the realized transmit pulse to build a
coherent dictionary and perform sequential range--angle estimation
with learned local correction and joint physical refinement.
Staged training first optimizes the image encoder and fusion
network under a fixed pretrained UE and baseline sensing DSP, and
then freezes the transmitters to adapt only the shared local
sensing convolutional neural network (CNN), separating waveform gains from sensing receiver gains.
The following subsections detail waveform fusion
(Section~\ref{sec:fuser}), UE reception (Section~\ref{sec:comm_rx}),
BS sensing (Section~\ref{sec:sens_rx}), and staged training
(Section~\ref{sec:training}).

\subsection{Cross-Scale Nonlinear Waveform Fusion}
\label{sec:fuser}
\label{sec:encoder}

Building on the complex-valued operations in
Section~\ref{sec:building_blocks}, the fusion network executes the
four steps below, with dimensions and numerical settings given in
Section~\ref{subsec:training_evaluation}.

\subsubsection{Source representation and feature initialization}
\label{subsec:image_representation}

The convolutional encoder $E_{\boldsymbol\psi}$ maps $\mathbf I$
to $2\Csf_z$ real feature channels at spatial resolution
$H_z\times W_z$ ($\Csf_z H_z W_z=\Psf\Lsf$)~\cite{bourtsoulatze2019deep},
then pairs and reshapes them into the communication signal
$\mathbf Z\in\mathbb C^{\Psf\times\Lsf}$ normalized to
$\|\mathbf Z\|_{\mathrm F}^2=2\Psf\Lsf$ so $\mathbf Z$ and
unit-magnitude $\mathbf S_0$ enter fusion on comparable energy
scales.
Inspired by deterministic phase lifting in neural
communication receivers~\cite{gansekoele2025relative}, we lift
each source $\mathbf V\in\{\mathbf S_0,\mathbf Z\}$ into $\Msf$
structured views ($\Lsf$ divisible by $\Msf$) via circular
shifts and phase rotations across pulses:
\begin{equation}
\mathcal E_m(\mathbf V)(p,\ell)
=
e^{j2\pi mp/\Msf}
\mathbf V\bigl(p,(\ell-m\Lsf/\Msf)\bmod\Lsf\bigr),
\label{eq:mode_expansion}
\end{equation}
for $m=0,\ldots,\Msf-1$.
The circular shifts align distant fast-time samples at a
common index so subsequent channel--mode mixing accesses
long-lag relations directly, while the phase rotations introduce
known variation across pulses without altering sample
magnitudes.
Choosing the view count to match the $\Msf$ baseband output
components is an architectural choice aligning the input and
output representations along one mode axis; stacking yields
$\mathbf s=\mathcal E(\mathbf S_0)$ and
$\mathbf z=\mathcal E(\mathbf Z)$ in
$\mathbb C^{\Msf\times\Psf\times\Lsf}$.

Separate shared complex $1\times1$ projections map
$\mathbf s$ and $\mathbf z$ to $\Csf$ feature channels,
forming the initial branch states
$\mathbf F_{\mathrm s}^{(0)}=\mathcal P_{\mathrm s}(\mathbf s)$
and
$\mathbf F_{\mathrm c}^{(0)}=\mathcal P_{\mathrm c}(\mathbf z)$
in $\mathbb C^{\Csf\times\Msf\times\Psf\times\Lsf}$.
Alongside these branches, a context encoder combines
communication CSI, the sensing covariance, and per-beam UE
coupling and sensing-prior energy into
$\mathbf c=f_{\mathrm{ctx}}(\mathbf h_{\mathrm c},
\bar{\mathbf R}_{\mathrm s},\mathbf B_{\mathrm{eff}})\in
\mathbb R^{d_{\mathrm{ctx}}}$.
From $\mathbf c$, bounded complex gains $\mathbf K_i(\mathbf c)$
($i=0,\ldots,N_{\mathrm{st}}$) are generated over channels and
modes and broadcast across $(\Psf,\Lsf)$.
At $i=0$, a complex $1\times1$ projection $\mathcal W_0$
($2\Csf\!\to\!\Csf$) initializes the shared state:
\begin{equation}
\mathbf F^{(0)}=\mathbf K_0(\mathbf c)\odot
\mathcal W_0[\mathbf F_{\mathrm s}^{(0)};\mathbf F_{\mathrm c}^{(0)}].
\label{eq:initial_joint_state}
\end{equation}
Context descriptors and gains are detailed in
Section~\ref{subsec:training_evaluation}.

\subsubsection{Bandwise spectral interaction}
\label{subsec:spectral_block}

\begin{figure}[!t]
\centering
\includegraphics[width=0.86\columnwidth]{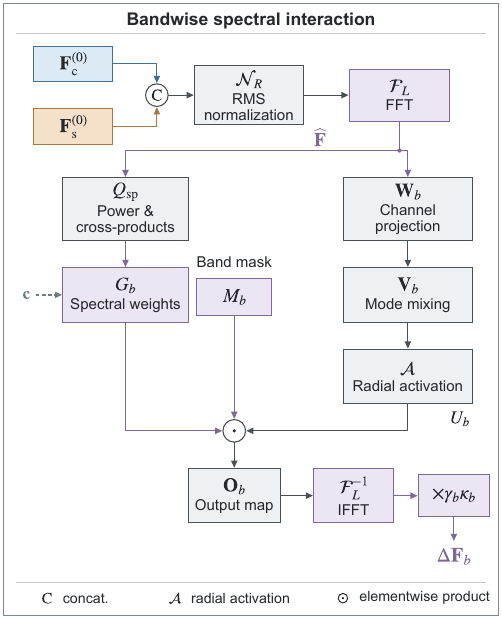}
\caption{Bandwise spectral interaction within band $b$.
Initial source spectra provide candidate features and adaptive weights.
Mask $M_b$, output projection, inverse DFT, and scaling by
$\gamma_b\kappa_b$ produce the increment $\Delta\mathbf F_b$.
Here, $\mathcal N_{\mathrm R}$ \mbox{denotes the RMS normalization $\mathcal N$}.}
\label{fig:spectral_interaction}
\end{figure}

From the initial branch states $\mathbf F_{\mathrm s}^{(0)}$ and
$\mathbf F_{\mathrm c}^{(0)}$, $N_{\mathrm b}$ spectral blocks
(Fig.~\ref{fig:spectral_interaction}) compute time-domain
increments $\Delta\mathbf F_b$ once per frame from the
normalized source spectra
\[
\widehat{\mathbf F}
=\mathcal F_{\Lsf}\!\left\{\mathcal N
([\mathbf F_{\mathrm s}^{(0)};\mathbf F_{\mathrm c}^{(0)}])\right\}
=[\widehat{\mathbf F}_{\mathrm s};\widehat{\mathbf F}_{\mathrm c}],
\]
avoiding repeated FFT/IFFT overhead across stages.

A fixed binary mask $M_b\in\{0,1\}^{\Lsf}$ selects band
$b\in\{1,\ldots,N_{\mathrm b}\}$ from a prescribed partition of
normalized absolute frequency $[0,1]$ (narrower at lower
frequencies; Section~\ref{subsec:training_evaluation}).
Within band $b$, a complex channel projection $\mathbf W_b$
($2\Csf\!\to\!\Csf$), per-channel $\Msf\times\Msf$ mode map
$\mathbf V_b$, and radial activation form candidate spectra
$\mathbf U_b=\mathcal A(\mathbf V_b\mathbf W_b\widehat{\mathbf F})$.
Using $\ell$ and $\chi$ from
Section~\ref{subsec:relationship_statistics}, and elementwise
conjugation $(\cdot)^*$, we map the $4\Csf$-channel real descriptors
$\mathbf Q_{\mathrm{sp}}=[\ell(\widehat{\mathbf F}_{\mathrm s});
\ell(\widehat{\mathbf F}_{\mathrm c});
\chi(\widehat{\mathbf F}_{\mathrm s}^{*}\odot\widehat{\mathbf F}_{\mathrm c})]$
to $\Csf$ channels via a real $1\times1$ convolution
$\mathcal L_b$ shared across modes.
Adding an affine offset from $\mathbf c$ for band $b$ (broadcast
over pulses and bins) yields adaptive weights in
$(G_{\min},G_{\max})$:
\[
\begin{aligned}
\mathbf G_b={}&G_{\min}+(G_{\max}-G_{\min})\operatorname{sigmoid}\!\bigl(
\mathcal L_b(\mathbf Q_{\mathrm{sp}})\\
&+\operatorname{reshape}_{\Csf\times \Msf}
(\mathbf A_b^{\mathrm{sp}}\mathbf c+\mathbf b_b^{\mathrm{sp}})
\bigr).
\end{aligned}
\]
Applying a shared complex $\Csf\!\to\!\Csf$ output map
$\mathbf O_b$ and inverse DFT gives the increment
\begin{equation}
\Delta\mathbf F_b=\gamma_b\kappa_b\mathcal F_{\Lsf}^{-1}
\!\left\{\mathbf O_b
[M_b\odot\mathbf G_b\odot\mathbf U_b]\right\},
\label{eq:spectral_update}
\end{equation}
where $\kappa_b\in(0,\kappa_{\max})$ and
$\gamma_b\in(-\gamma_{\max},\gamma_{\max})$ are learnable
scales. Initially, $\gamma_b=0$, so training starts with the
temporal backbone before activating each band
(Section~\ref{subsec:training_evaluation}).

\subsubsection{Adaptive temporal interaction}
\label{subsec:temporal_block}

\begin{figure}[t]
\centering
\includegraphics[width=0.81\columnwidth]{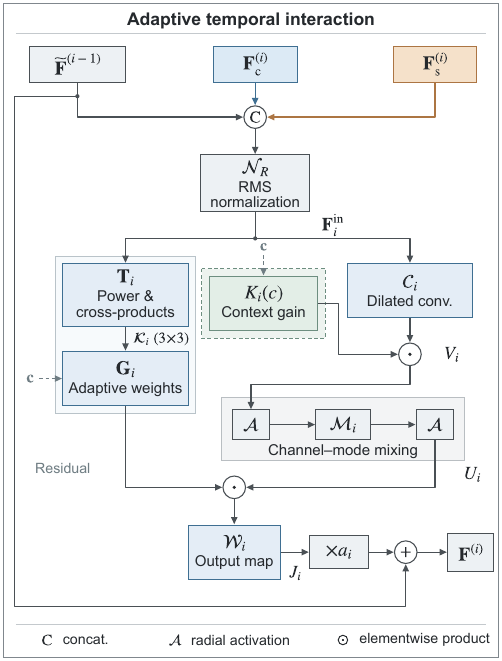}
\caption{Adaptive temporal interaction at stage $i$.
Normalized joint and source features generate candidates modulated by context and weights that vary across positions. Output projection and
residual scaling update the joint state.
Here, $\mathcal N_{\mathrm R}$ \mbox{denotes the RMS normalization $\mathcal N$}.}
\label{fig:temporal_interaction}
\end{figure}

The synthesis path evolves over $N_{\mathrm{st}}$ stages
(Fig.~\ref{fig:overall_architecture}(b)
and Fig.~\ref{fig:temporal_interaction}) using circularly padded
complex $3\times3$ convolutions over pulses and fast time.
At stage $i=1,\ldots,N_{\mathrm{st}}$, the two source branches
update $\mathbf F_{\mathrm s}^{(i-1)}$ and
$\mathbf F_{\mathrm c}^{(i-1)}$ to $\mathbf F_{\mathrm s}^{(i)}$
and $\mathbf F_{\mathrm c}^{(i)}$ via the complex residual
blocks~\cite{he2016deep} in
Fig.~\ref{fig:overall_architecture}(b) with fixed scale
$a_{\mathrm{src}}>0$.
The sensing branch uses exponentially growing fast-time
dilations $d_{\mathrm s,i}=2^{i-1}$ to capture pulse
autocorrelation over long lags, whereas the communication branch
uses undilated convolutions ($d_{\mathrm c,i}=1$) to preserve
local symbol fidelity.

Before temporal mixing, the shared state receives the spectral
increment at prescribed stages $\mathcal I_{\mathrm{sp}}$:
\begin{equation}
\widetilde{\mathbf F}^{(i-1)}=
\begin{cases}
\mathbf F^{(i-1)}+\Delta\mathbf F_b,
&i=i_b\in\mathcal I_{\mathrm{sp}},\\
\mathbf F^{(i-1)},&i\notin\mathcal I_{\mathrm{sp}},
\end{cases}
\label{eq:spectral_injection}
\end{equation}
allowing spectral cues to shape subsequent updates rather than
acting only as an output bias.
Normalizing the concatenated states yields
$\mathbf F_i^{\mathrm{in}}
=\mathcal N([\widetilde{\mathbf F}^{(i-1)};
\mathbf F_{\mathrm s}^{(i)};\mathbf F_{\mathrm c}^{(i)}])
=[\mathbf U_{\mathrm j};\mathbf U_{\mathrm s};\mathbf U_{\mathrm c}]$,
feeding parallel weighting and candidate paths.

In the weighting path, the descriptor tensor $\mathbf T_i$
concatenates the power statistics $\ell(\cdot)$ of
$(\mathbf U_{\mathrm j},\mathbf U_{\mathrm s},\mathbf U_{\mathrm c})$
with the conjugate-product statistics $\chi(\cdot)$ of all three
feature pairs, yielding $9\Csf$ real channels.
A real $3\times3$ circular convolution $\mathcal K_i$, shared
across modes, maps $\mathbf T_i$ to $\Csf$ channels.
Applying the same bounded sigmoid mapping as $\mathbf G_b$, with
$\mathcal K_i(\mathbf T_i)$ and stage-specific affine context
parameters $\mathbf A_i,\mathbf b_i$ broadcast over
$(\Psf,\Lsf)$, yields positive weights
$\mathbf G_i\in(G_{\min},G_{\max})$ that vary across
$(\Psf,\Lsf)$ with local feature relationships even at fixed
context.

In the candidate path, a dilated complex convolution
$\mathcal C_i$ ($3\Csf\!\to\!\Csf$, repeating multiscale
dilations $d_{\mathrm j,i}$ in
Section~\ref{subsec:training_evaluation}), channel--mode mixing
$\mathcal M_i$, and $1\times1$ projection $\mathcal W_i$ combine
contextual modulation and adaptive weighting:
\[
\begin{aligned}
\mathbf V_i&=\mathbf K_i(\mathbf c)\odot\mathcal C_i(\mathbf F_i^{\mathrm{in}}),\\
\mathbf U_i&=\mathcal A\bigl(\mathcal M_i(\mathcal A(\mathbf V_i))\bigr),\\
\mathcal J_i&=\mathcal W_i(\mathbf G_i\odot\mathbf U_i).
\end{aligned}
\]
With a bounded learnable scale $a_i\in(0,a_{\max})$
(Section~\ref{subsec:training_evaluation}), the shared state
updates as
\begin{equation}
\mathbf F^{(i)}=\widetilde{\mathbf F}^{(i-1)}+a_i\mathcal J_i.
\label{eq:joint_update}
\end{equation}

\subsubsection{Final projection and transmit waveform generation}
\label{subsec:cross_scale_assembly}

A shared complex $1\times1$ output head compresses the $\Csf$
channels of $\mathbf F^{(N_{\mathrm{st}})}$ into one complex
sample at each coordinate $(m,p,\ell)$
($\mathbb C^{\Csf\times\Msf\times\Psf\times\Lsf}\to
\mathbb C^{\Msf\times\Psf\times\Lsf}$), producing
$\mathbf S_{\mathrm{raw}}$.
Stacking the pulses from~\eqref{eq:array_mapping} yields
$\widetilde{\mathbf X}=[\widetilde{\mathbf X}_0,\ldots,
\widetilde{\mathbf X}_{\Psf-1}]$; for
$\|\widetilde{\mathbf X}\|_{\mathrm F}>0$, scaling
\begin{equation}
\mathbf X
=
\sqrt{\Psf\Lsf P_{\mathrm{tx}}}\,
\frac{\widetilde{\mathbf X}}
{\|\widetilde{\mathbf X}\|_{\mathrm F}}
\label{eq:array_waveform}
\end{equation}
enforces the average transmit-power constraint
in~\eqref{eq:frame_energy}.

\subsection{UE Reception Conditioned on the Reference and CSI}
\label{sec:comm_rx}

\begin{figure*}[!t]
\centering
\includegraphics[width=0.76\textwidth]{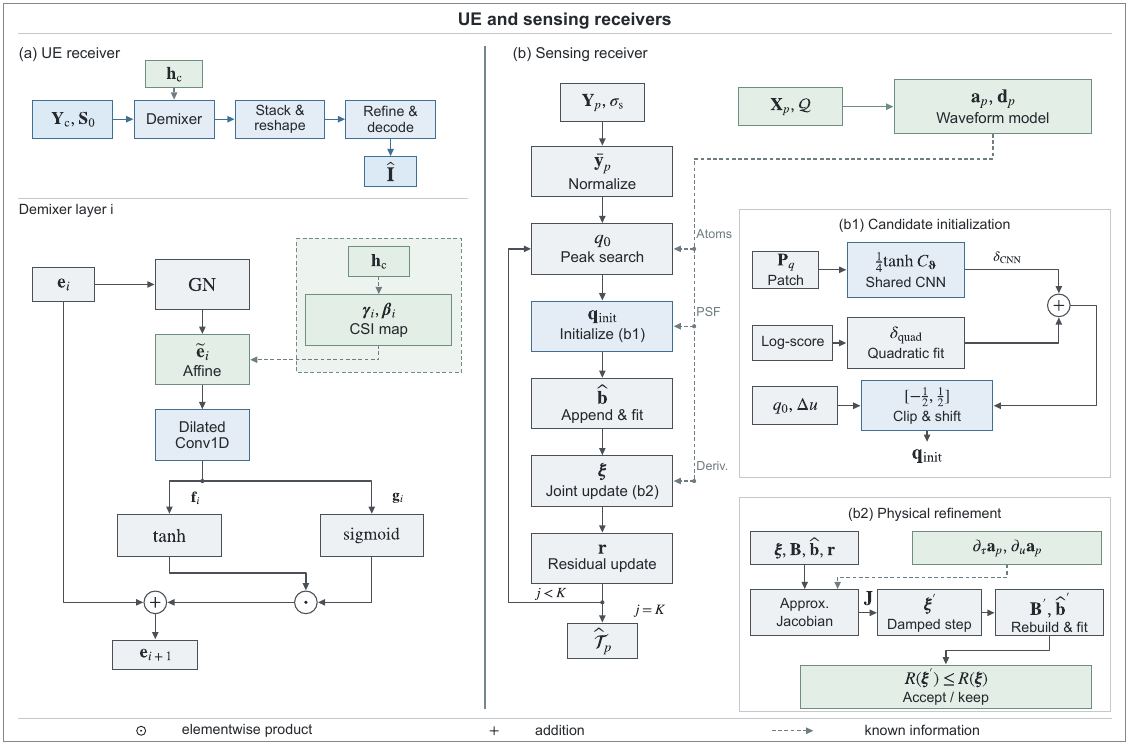}
\caption{Reception using available waveform information. (a) UE receiver: the known LFM reference and CSI condition demixing, and pulse outputs are stacked and reshaped to decode the transmitted image. The lower diagram details one demixer layer. (b) BS sensing receiver: the realized pulse defines the coherent search and physical refinement model; sequential localization repeats until $\Ksf$ targets are recovered. Insets (b1) and (b2) detail candidate initialization (shown for $\delta_{\max}=1/4$) and physical refinement, respectively.}
\label{fig:receivers}
\end{figure*}
The UE implements
$G_{\boldsymbol\omega}(\mathbf Y_{\mathrm c},\mathbf S_0,\mathbf h_{\mathrm c})$
in~\eqref{eq:task_maps} through per-pulse temporal demixing
followed by spatial image reconstruction
(Fig.~\ref{fig:receivers}(a)).
We reshape $\mathbf Y_{\mathrm c}$ into a $\Psf\times\Lsf$ array.
For each pulse, we stack the real and imaginary parts of
the received and reference signals to form a four-channel input
processed in parallel along fast time.
A stack of residual demixer layers applies single-group
normalization ($\operatorname{GN}$), affine modulation
$(\boldsymbol\gamma_i,\boldsymbol\beta_i)$ produced from
communication CSI~\cite{perez2018film} and broadcast over fast
time, and gated dilated 1D convolutions to capture multi-sample
fusion dependencies and suppress reference interference.

An output projection produces two channels per pulse, which are
stacked across all $\Psf$ pulses and reshaped to the encoder's
$2\Csf_z\times H_z\times W_z$ spatial feature layout.
A shared convolutional refinement and decoder network then
reconstructs $\widehat{\mathbf I}$.
Pretrained under~\eqref{eq:Lcomm} and held fixed during waveform
learning (Section~\ref{sec:training}), this common UE ensures
that observed communication gains reflect transmit waveform
design.

\Needspace{5\baselineskip}
\subsection{Waveform-Aware Sequential Sensing at the BS}
\label{sec:sens_rx}

In monostatic ISAC, the BS knows the realized pulse
$\mathbf X_p$ and constructs a waveform-dependent coherent
dictionary for range--angle estimation.
Unlike the baseline DSP receiver that picks all $\Ksf$ targets from
one score map, our sequential receiver (Fig.~\ref{fig:receivers}(b),
Algorithm~\ref{alg:sequential_sensing}) recovers targets iteratively
via residual coherent search, candidate initialization combining
parabolic fitting with a PSF-conditioned CNN, joint amplitude refitting, and continuous physical
refinement.

\textit{Coherent search using the realized waveform:}
For delay and sine-of-angle coordinates $\mathbf q=(\tau,u)$,
define the echo atom
\begin{equation}
\mathbf a_p(\tau,u)=\operatorname{vec}\!\left[
\mathbf a_{\mathrm r}(u)\mathcal D_{\tau}
\bigl(\mathbf a_{\mathrm t}^{T}(u)\mathbf X_p\bigr)\right].
\label{eq:echo_atom}
\end{equation}
With $\mathbf d_p(\tau,u)=\mathbf a_p(\tau,u)/
\|\mathbf a_p(\tau,u)\|_2$ and
$\bar{\mathbf y}_p=\operatorname{vec}(\mathbf Y_p)/\sigma_{\mathrm s}$,
\mbox{the coherent score is defined by}
\begin{equation}
\Lambda_p(\tau,u)=
|\mathbf d_p(\tau,u)^H\bar{\mathbf y}_p|^2.
\label{eq:mf}
\end{equation}
The physically masked grid $\mathcal Q$ has unit delay spacing and
sine-angle spacing $\Delta u$, with bounds and masking specified in
Section~\ref{sec:exp_setup}.
The baseline uses coherent matched
filtering~\cite{richards2005fundamentals}, peak search, hard
nonmaximum suppression over a prescribed local angle--delay
neighborhood around each selected peak, and parabolic interpolation
between bins.

\begin{algorithm}[!htbp]
\caption{Sequential localization using the realized pulse}
\label{alg:sequential_sensing}
\small
\begin{algorithmic}[1]

\Require Echo $\mathbf Y_p$, realized pulse $\mathbf X_p$,
target count $\Ksf$, noise scale $\sigma_{\mathrm s}$,
masked grid $\mathcal Q$, and trained CNN
$C_{\boldsymbol\vartheta}$.

\Ensure Estimated range and angle set $\widehat{\mathcal T}_p$.

\State $\bar{\mathbf y}_p\gets
\operatorname{vec}(\mathbf Y_p)/\sigma_{\mathrm s}$.

\State Normalize visible atoms from~\eqref{eq:echo_atom} to form
$\mathbf d_p(q)$ on $\mathcal Q$.

\State Initialize $\boldsymbol\xi\gets()$,
$\mathbf B\gets[\,]$, and
$\mathbf r\gets\bar{\mathbf y}_p$.

\For{$j=1,\ldots,\Ksf$}

    \State Evaluate $e_q$ and select $q_0$
    by~\eqref{eq:sequential_score} among valid candidates.

    \State Compute $\boldsymbol\delta_{\mathrm{quad}}$
    and form the local feature patch $\mathbf P_q$
    at $q_0$.

    \State Obtain $\mathbf q_{\mathrm{init}}$
    using~\eqref{eq:neural_correction}.

    \State Append $\mathbf q_{\mathrm{init}}$ to
    $\boldsymbol\xi$ and rebuild $\mathbf B(\boldsymbol\xi)$.

    \State Refit $\widehat{\mathbf b}$ and update
    $\mathbf r$ by~\eqref{eq:amplitude_fit}.

    \State Form $\mathbf J$
    by~\eqref{eq:projected_jacobian} and propose
    $\boldsymbol\xi'$ by~\eqref{eq:physical_update}.

    \State Set $\mathbf B'\gets\mathbf B(\boldsymbol\xi')$
    and refit $\widehat{\mathbf b}'$
    by~\eqref{eq:amplitude_fit}.

    \If{$R(\boldsymbol\xi')\leq R(\boldsymbol\xi)$}
        \State $(\boldsymbol\xi,\mathbf B,\widehat{\mathbf b})
        \gets
        (\boldsymbol\xi',\mathbf B',\widehat{\mathbf b}')$.
    \EndIf

    \State $\mathbf r\gets
    \bar{\mathbf y}_p-\mathbf B\widehat{\mathbf b}$.

\EndFor

\State \Return
$\widehat{\mathcal T}_p=
\{(c_0\tau_k/(2f_{\mathrm s}),\arcsin u_k)\}_{k=1}^{\Ksf}$.

\end{algorithmic}
\end{algorithm}

With multiple targets, superposed echoes bias subsequent peak
searches, so we adopt greedy residual detection and continuous
refinement~\cite{mamandipoor2016newtonized}.
After we append candidate $j$,
$\boldsymbol\xi=(\tau_1,u_1,\ldots,\tau_j,u_j)^T$ stacks the active
coordinates and
$\mathbf B=\mathbf B(\boldsymbol\xi)=
[\mathbf d_p(\tau_1,u_1),\ldots,\mathbf d_p(\tau_j,u_j)]$ collects
their normalized atoms (distinct from $\mathbf B_{\mathrm{eff}}$).
Since the columns of $\mathbf B$ are generally nonorthogonal, we
refit all amplitudes $\widehat{\mathbf b}$ with ridge parameter
$\epsilon>0$ for closely spaced targets:
\begin{equation}
\widehat{\mathbf b}=(\mathbf B^H\mathbf B+\epsilon\mathbf I)^{-1}
\mathbf B^H\bar{\mathbf y}_p,\qquad
\mathbf r=\bar{\mathbf y}_p-\mathbf B\widehat{\mathbf b}.
\label{eq:amplitude_fit}
\end{equation}
At the start of step $j$, $\mathbf B$ holds the $j-1$ active atoms;
writing $\mathbf d_q=\mathbf d_p(q)$, we select the valid candidate
maximizing
\begin{equation}
\frac{|\mathbf d_q^H\mathbf r|^2}{\max(e_q,\epsilon_e)},\qquad
e_q=1-\mathbf d_q^H\mathbf B
(\mathbf B^H\mathbf B+\epsilon\mathbf I)^{-1}\mathbf B^H\mathbf d_q.
\label{eq:sequential_score}
\end{equation}
For $\epsilon=0$ and $\mathbf B$ of full column rank, $e_q$ is the
candidate energy orthogonal to the active span ($e_q=1$ at $j=1$
when $\mathbf B$ is empty), so~\eqref{eq:sequential_score} measures
the reduction in residual energy from adding $q$ without favoring
atoms correlated with active targets.
Candidates with $e_q\leq\epsilon_e$, $\|\mathbf a_p(q)\|_2\leq\epsilon_a$
(invisible responses), or invalid coordinates are excluded for
stability.

\textit{Local learned correction:}
Define the waveform's local point-spread function (PSF) around a
selected grid point $q_0$ as the noiseless normalized matched-filter
response to a point target at $q_0$ over its
$N_{\mathrm p}\times N_{\mathrm p}$ angle--delay neighborhood
$\{q_j\}$, capturing pulse-dependent mainlobe shape and sidelobes.
A shared CNN $C_{\boldsymbol\vartheta}$ maps local residual
correlations and these PSF features to two real coordinate offsets.
With $\chi_j=\mathbf d_p(q_j)^H\mathbf r$,
$\chi_0=\mathbf d_p(q_0)^H\mathbf r$, and positive floors
$\epsilon_z,\epsilon_a$, the correlation $z_j$, local PSF sample
$s_j$, and logarithmic power $\ell_j$ features are
\begin{align*}
z_j&=\frac{\chi_j\chi_0^*}{|\chi_0|^2+\epsilon_z},\\
s_j&=\mathbf d_p(q_j)^H
\frac{\mathbf a_p(q_0)}{\max(\|\mathbf a_p(q_0)\|_2,\epsilon_a)},\\
\ell_j&=\log\!\left(
1+\frac{|\chi_j|^2}{\max(e_{q_j},\epsilon_e)}\right).
\end{align*}
The six channels of $\mathbf P_q\in\mathbb R^{6\times N_{\mathrm p}\times N_{\mathrm p}}$ are
\[
v_j(\Re z_j,\Im z_j,\Re s_j,\Im s_j,\ell_j,1),
\]
where $v_j=1$ for neighbors inside $\mathcal Q$ and zero otherwise.
Normalizing $\chi_j\chi_0^*$ by $|\chi_0|^2+\epsilon_z$ removes
the center echo phase and suppresses scaling by the target amplitude,
letting one shared CNN generalize across targets of varying
reflectivity.
Together with the local PSF samples $s_j$ of the realized pulse and
logarithmic power $\ell_j$, $\mathbf P_q$ enables local correction
from both response shape and waveform correlation.

Three-point parabolic fits to the log score
in~\eqref{eq:sequential_score} give a baseline offset
$\boldsymbol\delta_{\mathrm{quad}}\in[-1/2,1/2]^2$, which
waveform sidelobes and residual interference can bias.
The CNN compensates for this bias via a bounded shift:
\begin{equation}
\begin{aligned}
\mathbf q_{\mathrm{init}}&=\mathbf q_{\mathrm{grid}}+
\operatorname{diag}(1,\Delta u)\boldsymbol\delta,\\
\boldsymbol\delta&=\operatorname{clip}_{[-1/2,1/2]}
\!\left(\boldsymbol\delta_{\mathrm{quad}}
+\delta_{\max}\tanh C_{\boldsymbol\vartheta}(\mathbf P_q)\right),
\end{aligned}
\label{eq:neural_correction}
\end{equation}
where $\mathbf q_{\mathrm{grid}}=q_0$ and
$\delta_{\max}\in(0,1/2)$ keeps $\mathbf q_{\mathrm{init}}$ inside
the local refinement basin.

\textit{Physical refinement:}
Since initialization updates only the newest target while
overlapping echoes also bias earlier ones, variable
projection~\cite{golub1973differentiation} jointly refines
the active coordinates $\boldsymbol\xi$ to minimize
$R(\boldsymbol\xi)=\|\bar{\mathbf y}_p-\allowbreak
\mathbf B(\boldsymbol\xi)\widehat{\mathbf b}(\boldsymbol\xi)\|_2^2$
with amplitudes from~\eqref{eq:amplitude_fit}.
Let $\widehat\beta_k=\widehat b_k/\allowbreak\|\mathbf a_p(\tau_k,u_k)\|_2$
and $\mathbf D_j=\operatorname{diag}(1,\Delta u,\ldots,\allowbreak 1,\Delta u)$.

This gives the approximate projected Jacobian
\begin{equation}
\begin{aligned}
\mathbf J_0&=\bigl[\widehat\beta_1\partial_{\tau_1}\mathbf a_p,\,
\widehat\beta_1\partial_{u_1}\mathbf a_p,\,\ldots,\,
\widehat\beta_j\partial_{u_j}\mathbf a_p\bigr]\mathbf D_j,\\
\mathbf J&=\mathbf J_0-\mathbf B
(\mathbf B^H\mathbf B+\epsilon\mathbf I)^{-1}\mathbf B^H\mathbf J_0.
\end{aligned}
\label{eq:projected_jacobian}
\end{equation}
Atom derivatives with respect to $(\tau_k,u_k)$ are evaluated
analytically from~\eqref{eq:echo_atom}; omitting the higher-order
derivative of amplitude refitting avoids second-order terms while
providing a practical descent step.

Let $\mathbf H=\Re(\mathbf J^H\mathbf J)$,
$\mathbf g=\Re(\mathbf J^H\mathbf r)$, and define the diagonal damping matrix by
$\boldsymbol\Lambda(i,i)=\lambda_{\mathrm d}\max(\mathbf H(i,i),\epsilon_h)+\epsilon_\lambda$
for positive
$\lambda_{\mathrm d},\epsilon_h,\epsilon_\lambda$
(Section~\ref{sec:exp_setup}).
We clip the step to half a cell to avoid overshoot in
noise or for closely spaced targets:
\begin{equation}
\boldsymbol\xi'=\Pi_{\Omega}\!\left[
\boldsymbol\xi+\mathbf D_j\operatorname{clip}_{[-1/2,1/2]}
\bigl((\mathbf H+\boldsymbol\Lambda)^{-1}\mathbf g\bigr)\right],
\label{eq:physical_update}
\end{equation}
where $\Pi_{\Omega}$ clips all active $(\tau_k,u_k)$ to the
Table~\ref{tab:params} support $\Omega$.
Algorithm~\ref{alg:sequential_sensing} accepts $\boldsymbol\xi'$
only if $R(\boldsymbol\xi')\leq R(\boldsymbol\xi)$, so the
residual energy cannot increase and the new target is retained.

\Needspace{5\baselineskip}
\subsection{Task-Oriented Staged Training}
\label{sec:training}

We address~\eqref{eq:task_formulation} in two stages with the
pretrained UE held fixed: first optimizing the image encoder and
fusion operator under baseline sensing DSP, and then freezing
the trained transmitters to adapt only the local sensing CNN.
During transmitter training, the sensing expectation
in~\eqref{eq:joint_task_loss} is estimated per frame by
averaging $\mathcal L_{\mathrm{RA}}$ over $\Qsf$ uniformly
sampled pulses ($\Psf_{\mathrm{obs}}=1$ per receiver call).

\subsubsection{Waveform optimization}
For each task weight $w$, we learn a separate encoder--fusion
pair under the baseline DSP $\mathcal R_{\mathrm{base}}$ from
Section~\ref{sec:sens_rx}:
\begin{equation}
\min_{\boldsymbol\psi,\boldsymbol\phi}\;
J_w\bigl(\boldsymbol\psi,\boldsymbol\phi,
\mathcal R_{\mathrm{base}}\bigr),
\label{eq:waveform_learning}
\end{equation}
with transmit power enforced by~\eqref{eq:array_waveform}.
Training against fixed $\mathcal R_{\mathrm{base}}$ avoids
differentiating through iterative refinement while compelling
the transmitter itself to form clean coherent responses.
Because peak selection and suppression are discrete, we retain
hard DSP estimates $\widehat{\mathbf t}_{\mathrm{hard}}$
(including bin interpolation) in the forward loss and use soft
peak estimates $\widehat{\mathbf t}_{\mathrm{soft}}$ from a
sequential decoder as a straight-through backward
surrogate~\cite{bengio2013estimating}:
\begin{equation}
\widehat{\mathbf t}_{\mathrm{ST}}
=\operatorname{sg}\!\left(\widehat{\mathbf t}_{\mathrm{hard}}
-\widehat{\mathbf t}_{\mathrm{soft}}\right)
+\widehat{\mathbf t}_{\mathrm{soft}},
\label{eq:ste}
\end{equation}
where $\operatorname{sg}$ stops gradient propagation.
At each step $k$, a masked softmax of the log coherent scores at
temperature $T$ defines the weighted-mean coordinate
$\widehat{\mathbf t}_{\mathrm{soft},k}$, while the detached hard
maximum determines the next exclusion region.
Discrete selections and target assignments are detached,
retaining gradients through the physical channel and sensing
model to both $E_{\boldsymbol\psi}$ and $F_{\boldsymbol\phi}$.

\setlength{\textfloatsep}{6pt plus 2pt minus 2pt}
\setlength{\dbltextfloatsep}{6pt plus 2pt minus 2pt}
\begin{table}[!t]
    \centering
    \caption{Main system and scene parameters.}
    \label{tab:params}
    \footnotesize
    \setlength{\tabcolsep}{4pt}
    \begin{tabular}{ll}
    \toprule
    Parameter & Value \\
    \midrule
    Carrier / sampling rate & 2.45 GHz / 150 MHz \\
    Total average transmit power & $P_{\mathrm{tx}}=1$ W (30 dBm) \\
    LFM bandwidth & 150 MHz \\
    Tx / Rx elements; spacing & $8/8$; $\lambda/2$ \\
    Frame pulses / pulse samples & $\Psf=16$, $\Lsf=256$ \\
    Waveform components / observed pulses & $\Msf=4$, $\Psf_{\mathrm{obs}}=1$ \\
    Training target count & $\Ksf=3$ \\
    Range / angle support & $[15,65]$ m / $[-60^\circ,60^\circ]$ \\
    Support of reflection amplitudes & $[0.5,1.0]$ \\
    Angle / delay points before masking & $64/60$ \\
    Valid angle / delay points & $55/50$ \\
    Image resolution & $256\times256$ \\
    Training SNR support & $[8,20]$ dB \\
    Reference sensing power & $P_{\mathrm{ref}}\approx1.9817$ \\
    \bottomrule
    \end{tabular}
\end{table}

\subsubsection{Adaptation of the sensing receiver}
With all trained transmitters frozen, we adapt only the shared
CNN parameters $\boldsymbol\vartheta$ of the sequential receiver
$\mathcal R_{\boldsymbol\vartheta}$ in Section~\ref{sec:sens_rx}
by minimizing the normalized localization loss
$\mathcal L_{\mathrm{RA}}/n_{\mathrm s}$ from~\eqref{eq:Lsens}
over a pooled training cache $\mathcal D_{\mathrm{Rx}}$ spanning
transmitters, task weights, and waveform configurations
(Section~\ref{sec:exp_setup}).
Pooling prevents overfitting to a single waveform shape and
encourages reliance on PSF features; updates detach discrete
selections and assignments while backpropagating through
continuous correction and physical refinement.

\begin{table*}[!tb]
\centering
\caption{Waveform and UE configurations. Main waveform comparisons use baseline sensing DSP with each complete realized waveform.}
\label{tab:baselines}
\footnotesize
\setlength{\tabcolsep}{4pt}
\renewcommand{\arraystretch}{1.05}
\begin{tabular}{p{0.22\textwidth}p{0.40\textwidth}p{0.31\textwidth}}
\toprule
\textbf{Configuration} & \textbf{Waveform construction} & \textbf{UE configuration}\\
\midrule
Proposed & Temporal/spectral updates of a shared state
& Shared UE using reference and CSI\\
TD superposition~\cite{tagliaferri2023integrated} & Fixed source combination, $\rho=0.5$ & Same UE processing\\
Learned spectral linear & Complex source mixing in eight bands; 512 real parameters
& Same UE processing\\
Temporal nonlinear & Adaptive multiscale temporal features; no spectral path & Same UE processing\\
Fixed FDM with adapted UE~\cite{mao2022waveform} & Fixed complementary subbands and source filters
& Matched subband UE, adapted for a fixed Tx\\
Optimized FDM~\cite{mao2022waveform} & \leavevmode Four transformed views of the image code; sensing powers and phases learned on fixed subcarriers & Matched subband UE, jointly trained\\
\bottomrule
\end{tabular}
\end{table*}

\section{Experimental Results}
\label{sec:experiments}

We evaluate how waveform construction shapes the tradeoff
between image reconstruction and range--angle localization, and
what additional localization gains come from sensing receiver
processing.
Across various weights $w\in\{0,0.1,\ldots,1\}$ for the objective function in~\eqref{eq:task_formulation}, we compare the proposed waveforms with
TD superposition, learned spectral linear fusion, and a temporal
nonlinear ablation under a shared fixed UE and baseline sensing
DSP, while FDM configurations with matched UEs provide
complementary comparisons.
We examine noise sensitivity by varying the communication
receive signal-to-noise ratio (SNR) and reference sensing SNR separately.
With the proposed waveforms fixed, we then compare baseline
DSP against sequential recovery with and without learned local
correction, and conclude by comparing autocorrelation and
ambiguity of a realized pulse with those of the LFM
reference.

\subsection{Experimental Setup}
\label{sec:exp_setup}

\subsubsection{System, data, and metrics}

We adopt $\Msf=4$ baseband waveform components as a fixed
transmitter configuration, and construct the prescribed sensing
covariance over the sector $\Theta_{\mathrm s}=[-45^\circ,45^\circ]$
($\theta_{\mathrm d}=45^\circ$).
The communication channel \mbox{satisfies
$\mathbf h_{\mathrm c}\sim\mathcal{CN}(\mathbf0,\mathbf I_{\Nsf_{\mathrm t}})$}.

To include targets beyond this design sector, each sensing
decision involves $\Ksf=3$ point targets with
$r_{k,p}\sim\mathcal U[15,65]$~m and
$\theta_{k,p}\sim\mathcal U[-60^\circ,60^\circ]$,
sampled independently across targets with no minimum separation
(Table~\ref{tab:params}).
The echo coefficients are real, with no added reflection phase
or range attenuation. They satisfy $\alpha_{k,p}=\alpha_k$, with $\alpha_k\sim\mathcal U[0.5,1]$ remaining constant over all pulses within the same frame.

The communication receive SNR
$\Gamma_{\mathrm c}$ and reference sensing SNR $\Gamma_{\mathrm s}$
are expressed in dB, both with a nominal value of 10~dB.
Their noise variances are
\[
\sigma_{\mathrm c}^2=P_{\mathrm c}10^{-\Gamma_{\mathrm c}/10},\qquad
\sigma_{\mathrm s}^2=P_{\mathrm{ref}}10^{-\Gamma_{\mathrm s}/10},
\]
where $P_{\mathrm c}=(\Psf\Lsf)^{-1}
\|\mathbf h_{\mathrm c}^{T}\mathbf X\|_{\mathrm F}^{2}$
is the received power averaged over all pulse samples in the absence of noise.

For the grid in Table~\ref{tab:params}, the sine-angle spacing is
$\Delta u=2/64$, from $-1$ to $1-2/64$ (first point clipped
to $-0.999$); unit-spaced delay indices run from $10$ to $69$.
For sequential recovery, masking retains $u\in[-0.84375,0.84375]$
and \mbox{delay indices $16$--$65$}.
Baseline nonmaximum suppression excludes six angle indices and three
delay indices around each peak.
The sequential sensing receiver uses $N_{\mathrm p}=5$,
$\delta_{\max}=1/4$, $\lambda_{\mathrm d}=10^{-3}$,
$\epsilon=\epsilon_z=\epsilon_\lambda=10^{-6}$,
$\epsilon_e=\epsilon_h=10^{-5}$, and $\epsilon_a=10^{-7}$.

We report PSNR and
SSIM for image reconstruction.
For a fixed image intensity range, PSNR is a
monotonic function of pixelwise MSE, while
the SSIM term in~\eqref{eq:Lcomm} additionally
encourages structural fidelity.
Localization metrics and target assignment follow
Section~\ref{ssec:sens}.
The structural weight in~\eqref{eq:Lcomm}
is fixed at $\lambda_{\mathrm{SSIM}}=0.08$
for all compared methods.
The loss scales $r_{\mathrm{ref}}\approx0.3931$~m,
$\theta_{\mathrm{ref}}\approx1.326^\circ$, $n_{\mathrm c}\approx0.01886$,
and $n_{\mathrm s}\approx1.2992$, together with $P_{\mathrm{ref}}$
(Table~\ref{tab:params}), are calibrated on training data
and fixed across methods and task weights.
Relative reductions are computed from errors averaged equally over all
eleven weights; the same calculation is repeated within each paired bootstrap resample \mbox{using images as clusters}.

\subsubsection{Comparison design}
The proposed transmitter, the two linear baselines (TD superposition and learned spectral linear fusion), and the temporal nonlinear variant share
the encoder initialization, fixed UE processing, source
normalizations and deterministic lifting (Sections~\ref{ssec:tx}
and~\ref{subsec:image_representation}), beamforming
matrix~\eqref{eq:effective_basis}, array
mapping~\eqref{eq:array_mapping}, and power
normalization~\eqref{eq:array_waveform}, isolating the effect of
the fusion operator (Table~\ref{tab:baselines}).
From the lifted inputs $\mathbf s$ and $\mathbf z$,
TD superposition~\cite{tagliaferri2023integrated} gives
\[
\mathbf S_{\mathrm{TD}}=\sqrt{1-\rho}\,\mathbf s+\sqrt{\rho}\,\mathbf z,
\qquad\rho=0.5,
\]
without further branch normalization.
With hats denoting $\mathcal F_{\Lsf}$ transforms, learned
spectral linear fusion is
\[
\widehat{\mathbf S}_{\mathrm{SL}}(:,p,f)=
\mathbf A_{\mathrm s,b(f)}\widehat{\mathbf s}(:,p,f)
+\mathbf A_{\mathrm c,b(f)}\widehat{\mathbf z}(:,p,f),
\]
where $b(f)=1+\min(7,\lfloor16|f|\rfloor)$ divides absolute
frequency $f$ (in cycles/sample) into eight equal-width bands.
Each band uses complex $\Msf\times\Msf$ matrices shared across
pulses and bins. An inverse FFT gives the time-domain output
before the shared array mapping.
For both FDM baselines, the centered half of the
DFT bins is assigned to communication and the
complementary half to sensing~\cite{mao2022waveform},
with equal frame energy allocated to the
two sources at every task weight.
Their matched UEs extract the communication
subband and equalize the channel gain before
image recovery.

Fixed FDM first trains the transmitter under
the common UE and then adapts a matched subband
UE with the transmitter frozen.
Optimized FDM jointly trains its encoder,
sensing resources, and matched UE.
Its four-mode construction filters cyclic views
of the same image code into the communication
subband and uses the communication beam and three null-space
directions of $\mathbf h_{\mathrm c}^T$ in
$\mathbf B_{\mathrm{eff}}$.
The three sensing codes use the leading
covariance eigenvectors, with learned
subcarrier powers and phases in the
complementary subband.

The separately trained temporal nonlinear
control retains temporal branches, adaptive
joint weighting, and physical conditioning,
but omits spectral interaction.
The fusion models are not capacity matched.

\renewcommand{\topfraction}{0.99}
\renewcommand{\textfraction}{0.01}
\setlength{\floatsep}{2pt plus 1pt minus 1pt}
\setlength{\textfloatsep}{3pt plus 1pt minus 1pt}
\setlength{\dblfloatsep}{1pt plus 1pt minus 0pt}
\setlength{\dbltextfloatsep}{4pt plus 1pt minus 1pt}
\setlength{\abovecaptionskip}{1.5pt}
\clubpenalty=10000
\widowpenalty=10000

\begin{figure*}[!tb]
    \centering
    \includegraphics[width=0.75\textwidth]
    {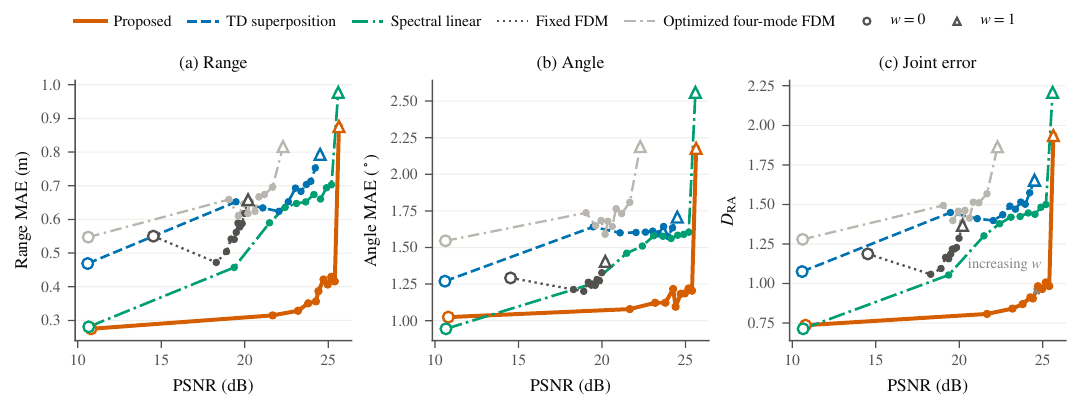}
    \caption{Tradeoffs on the development set between PSNR and (a) range MAE,
(b) angle MAE, and (c) normalized localization error.
Curves span eleven task weights; open circles and triangles mark
$w=0$ and $w=1$, respectively. All use the baseline DSP receiver.
The three methods other than FDM share the UE receiver; TD uses $\rho=0.5$,
and FDM uses UEs matched to each configuration.}
    \label{fig:sensing_comm_tradeoff}
\end{figure*}

\begin{figure}[!t]
    \centering
    \includegraphics[width=0.84\columnwidth]
    {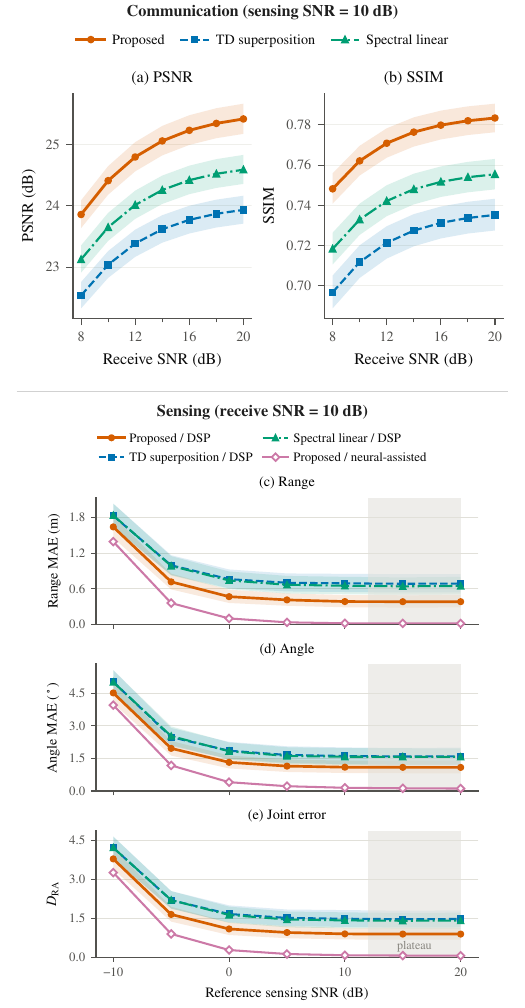}
    \caption{Noise sensitivity on the development set for the trained waveforms fixed at $w=0.5$ ($\Ksf=3$): (a) PSNR and (b) SSIM vs.\ receive SNR (sensing at 10~dB); (c) range MAE, (d) angle MAE, and (e) normalized localization error vs.\ reference sensing SNR (communication at 10~dB). DSP denotes baseline peak search; neural assistance denotes sequential recovery with local correction. Bands show conditional 95\% bootstrap intervals; gray shading marks the high-SNR plateau.}
    \label{fig:noise_sensitivity}
\end{figure}

\begin{figure}[!htb]
\centering
\includegraphics[width=0.69\columnwidth]{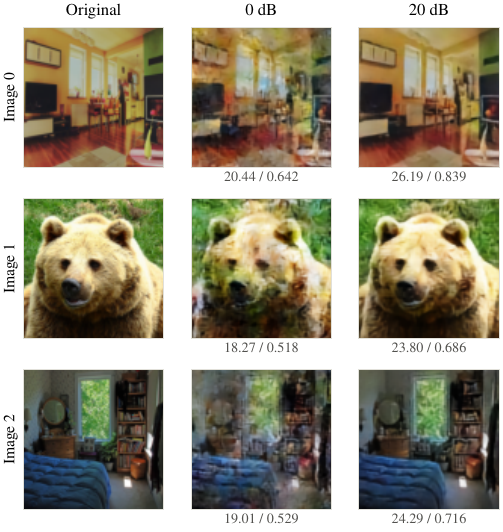}
\caption{Original images and reconstructions by the proposed method for development
images 0--2 at $w=0.5$. Reconstruction columns use 0 and 20~dB
receive SNR; labels give PSNR (dB)/SSIM.}
\label{fig:recon_visual}
\end{figure}

\subsubsection{Training and evaluation}
\label{subsec:training_evaluation}
The shared UE and encoder initialization came from the final exponentially averaged parameters of a reference transceiver with $\Msf=4$ waveform components, conditioned on LFM and trained for 60 epochs. Its complex temporal operator fused lifted image and LFM features using CSI and covariance, followed by spatial mapping and transmit-power normalization.
Reference pretraining updated the encoder, fusion operator,
and UE throughout using losses for image transmission and LFM ambiguity.

Unless otherwise stated, the proposed fusion architecture uses
$H_z=W_z=8$, $\Csf_z=64$, $\Csf=4$, $d_{\mathrm{ctx}}=32$,
$\epsilon_0=10^{-8}$, $N_{\mathrm{st}}=8$ stages, and
$N_{\mathrm b}=4$ spectral bands injected at
$\mathcal I_{\mathrm{sp}}=\{1,3,5,7\}$, partitioning normalized
absolute frequency into $[0,1/8]$, $(1/8,1/4]$, $(1/4,1/2]$, and
$(1/2,1]$.
The joint branch uses $\mathbf d_{\mathrm j}=(1,2,4,8,1,2,4,8)$.
Bounded modulation and gating parameters are set to
$\alpha_{\mathrm m}=\kappa_{\max}=0.35$, $\alpha_{\mathrm p}=\pi/2$,
$G_{\min}=0.25$, $G_{\max}=1.75$, $\gamma_{\max}=a_{\max}=0.5$,
$\beta_{\mathrm g}=4$, $a_{\mathrm{src}}=0.1$, $N_{\mathrm g}=4$,
and $\epsilon_{\mathrm n}=10^{-6}$, where the learnable scales are
parameterized as
$\kappa_b=\kappa_{\max}\operatorname{sigmoid}(\kappa_b^{\mathrm{raw}})$,
$\gamma_b=\gamma_{\max}\tanh(\beta_{\mathrm g}g_b)$
(initialized at $g_b=0$), and
$a_i=a_{\max}\operatorname{sigmoid}(a_i^{\mathrm{raw}})$.
In $f_{\mathrm{ctx}}$, each column $\mathbf b_m$ of
$\mathbf B_{\mathrm{eff}}$ gives normalized UE coupling
$v_m=\mathbf h_{\mathrm c}^{T}\mathbf b_m /\allowbreak
\max(\|\mathbf h_{\mathrm c}\|_2,\epsilon_0)$ and sensing-prior
energy $s_m=\max(\Re\{\mathbf b_m^H\bar{\mathbf R}_{\mathrm s}\mathbf b_m\},0)$,
yielding seven per-beam descriptors---$\mathbf 1_{\{m=0\}}$,
$|v_m|^2$, $s_m$, $s_m/\max(\sum_{m'}s_{m'},\epsilon_0)$,
$\log(s_m+\epsilon_0)$, $\Re v_m$, and $\Im v_m$---which are
embedded alongside the real and imaginary CSI and covariance entries
by multilayer perceptrons to form $\mathbf c$.
Affine maps of $\mathbf c$ produce real $\Csf\times\Msf$ arrays
$\mathbf L_i(\mathbf c)$ and $\boldsymbol\Phi_i(\mathbf c)$, yielding
gains
$\mathbf K_i(\mathbf c)=\exp(\alpha_{\mathrm m}\tanh\mathbf L_i(\mathbf c)
+j\alpha_{\mathrm p}\tanh\boldsymbol\Phi_i(\mathbf c))$.

Starting from the common encoder initialization,
waveform training used Adam, batches of 32 frames,
and 60 epochs on a COCO stream of 10\,000 images~\cite{lin2014microsoft}.
Epochs 1--30 used $\Qsf=1$, with peak and floor learning rates
$10^{-4}$ and $2.5\times10^{-5}$; epochs 31--60 used $\Qsf=4$,
with $2.5\times10^{-5}$ and $10^{-6}$, respectively.
Each phase used three warmup epochs followed by cosine decay.
Temperature was fixed at $T=0.025$. Residual scales in the joint blocks were
initialized to $0.28$, and the four bandwise spectral scales to
$(\kappa_1,\kappa_2,\kappa_3,\kappa_4)=(0.10,0.12,0.14,0.16)$.

One local network per receiver seed was adapted for eight epochs on
COCO train2017 caches balanced across eleven weights and the four
configurations other than FDM in Table~\ref{tab:baselines}.
This network served all configurations.

Evaluation used $w\in\{0,0.1,\ldots,1\}$, 512 COCO val2017 development
images and 512 test2017 images unused in training or method selection.
Models and evaluation rules were fixed before testing, with scenes,
channels and noise paired across methods. Each image supplies 16 separate
decisions based on individual pulses; SNR sweeps and examples use $w=0.5$.
Full eleven-weight curves use one training seed, supplemented by three-seed verification at $w\in\{0.2,0.5,0.8\}$; results with neural assistance average three receiver training seeds unless specified. Intervals use paired bootstrap resampling with images as clusters, conditional on trained models.

\subsection{Gains from Nonlinear Waveform Fusion}

\begin{figure}[!tb]
\centering
\includegraphics[width=0.68\columnwidth]{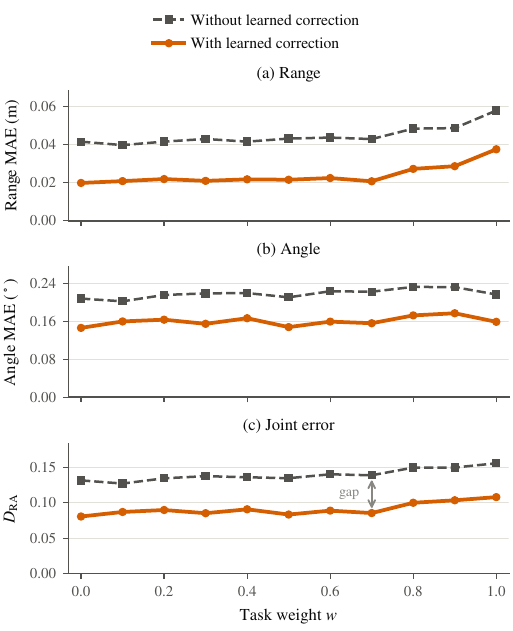}
\caption{Ablation of local correction with the proposed waveforms fixed:
(a) range MAE, (b) angle MAE, and (c) normalized localization error.
Both sequential variants share quadratic initialization and one physical
refinement per target addition. Points average 512 development images
at 10~dB reference sensing SNR; the corrected curve also averages
\mbox{three seeds for receiver training}.}
\label{fig:receiver_contribution}
\end{figure}

\begin{figure}[!t]
\centering
\setlength{\abovecaptionskip}{2pt}
\includegraphics[
    width=0.79\columnwidth,
    trim=0bp 7.5bp 0bp 8.5bp,
    clip
]{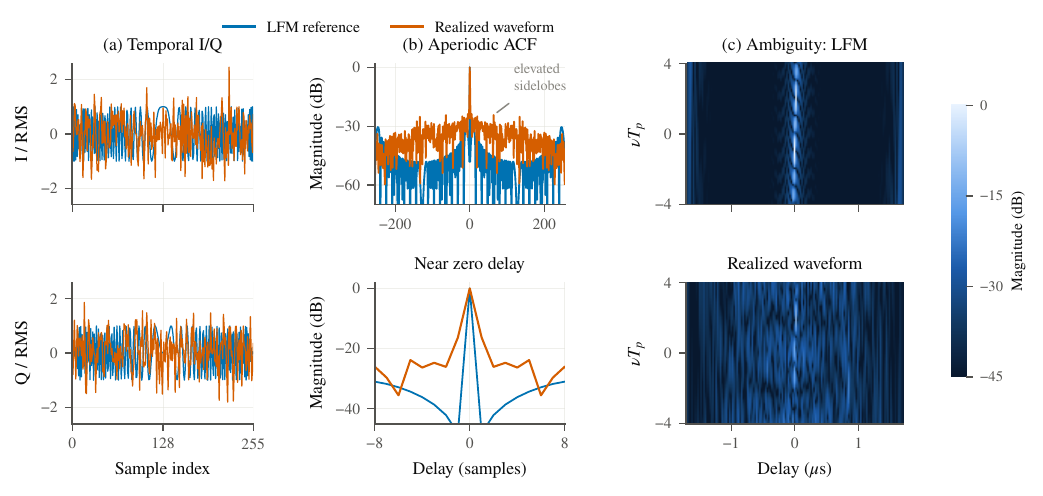}
\caption{LFM reference and realized proposed waveform (image~0, pulse~0):
(a) I/Q from antenna 0 normalized by each waveform's RMS;
(b) aperiodic autocorrelation and a zoom around zero delay;
(c) ambiguity magnitude. Correlations are summed coherently across
antennas and normalized by total pulse energy.
For (c), we modulate the undelayed signal by $e^{-j2\pi\nu\ell/f_{\mathrm s}}$;
$\nu$ is the Doppler frequency and $T_p=\Lsf/f_{\mathrm s}$ is the useful pulse duration (excluding the CP).
LFM has no spatial mapping; localization uses Section~\ref{ssec:sens}.}
\label{fig:waveform_analysis}
\end{figure}

\label{sec:waveform_performance}
\label{subsec:tradeoff}

Fig.~\ref{fig:sensing_comm_tradeoff} compares five waveforms on the
development set across $w\in\{0,0.1,\ldots,1\}$.
The proposed waveform achieves higher PSNR than both linear controls
at all eleven weights, and lower $D_{\mathrm{RA}}$ at ten of eleven
weights against each control (except $w=1$ vs.\ TD superposition and
$w=0$ vs.\ spectral linear fusion). Relative to fixed FDM and optimized FDM with four modes, evaluated with their respective
UE receivers matched to their subbands, both metrics improve at
nine and ten weights, respectively. At $w=1$, the localization term vanishes from the waveform
learning objective~\eqref{eq:waveform_learning}.
Compared with nearby operating points that retain sensing
supervision, the proposed waveform gains little additional
PSNR at this endpoint while its localization error under the
baseline DSP rises sharply.

Independent testing on 512 previously unused images confirms the joint
improvement under the common UE and baseline sensing DSP. With means
weighted equally over all eleven task weights, the proposed waveform reduces
$D_{\mathrm{RA}}$ by 29.0\% versus TD superposition (95\% confidence interval:
[20.9\%, 36.6\%]) and 27.0\% versus learned spectral linear fusion
(95\% confidence interval: [19.2\%, 34.4\%]). Mean PSNR gains are 1.40 and
0.82~dB, respectively. Both metrics improve at ten of eleven weights in $\{0,0.1,\ldots,1\}$
against each control.

We also compare against a separately trained temporal nonlinear
variant on the development set: mean PSNR is nearly identical, while
mean $D_{\mathrm{RA}}$ drops from $1.0015$ to $0.9950$ ($0.65\%$),
showing that the temporal nonlinear path retains most gains and the
spectral branch adds a modest improvement.
At $w\in\{0.2,0.5,0.8\}$ on the test set, the proposed method
outperforms both linear controls on both metrics for each of the
three transmitter seeds under baseline DSP ($24.36\pm0.07$~dB /
$D_{\mathrm{RA}}=0.990\pm0.034$ vs.\ $22.75\pm0.02$~dB /
$1.561\pm0.006$ for TD and $23.34\pm0.01$~dB / $1.502\pm0.016$ for
spectral linear; $0.112\pm0.004\to0.101\pm0.002$ with frozen
sequential/CNN recovery).
Fixing $\mathbf G_i\equiv\mathbf 1$ and $\mathbf G_b\equiv\mathbf 1$
keeps baseline-DSP metrics comparable ($24.28$ vs.\ $24.28$~dB;
$D_{\mathrm{RA}}=0.988$ vs.\ $1.022$, 95\% intervals spanning zero)
while far surpassing linear controls, indicating that the nonlinear
backbone drives the main gain, with full gating slightly better under
frozen sequential sensing ($0.100$ vs.\ $0.108$ with local CNN).

\subsection{Noise Sensitivity of the Learned Waveforms}
\label{sec:exp_comm}

Fig.~\ref{fig:noise_sensitivity} shows the development-set results
for waveforms trained at $w=0.5$. We vary one SNR at a time,
holding the other at 10~dB. Panels (a) and (b) show PSNR and
SSIM versus receive SNR for the shared UE.
Across 8--20~dB, the proposed nonlinear fusion outperforms both
linear controls while maintaining lower 10~dB sensing error
(Fig.~\ref{fig:noise_sensitivity}(c)--(e)); at 20~dB, its PSNR
exceeds that of learned spectral linear fusion by 0.829~dB.
Fig.~\ref{fig:recon_visual} shows qualitative reconstructions by
the proposed method at 0 and 20~dB receive SNR, illustrating
graceful degradation below the training range and clearer detail
recovery at high SNR.

In Fig.~\ref{fig:noise_sensitivity}(c)--(e), we evaluate range
MAE, angle MAE, and normalized localization error $D_{\mathrm{RA}}$
versus reference sensing SNR ($-10$ to $20$~dB).
Under baseline DSP, the proposed waveforms achieve lower errors
than both linear controls across all tested sensing SNRs while
retaining higher 10~dB PSNR and SSIM
(Fig.~\ref{fig:noise_sensitivity}(a)--(b)).
Baseline DSP errors reach a high-SNR plateau, whereas sequential
recovery with neural assistance substantially lowers this floor,
separating waveform gains under fixed processing from receiver
refinement gains.

\Needspace{4\baselineskip}
\subsection{Contribution of Sequential Recovery and Local Learning}
\label{sec:exp_sens}

With the proposed waveforms fixed, we compare three receivers
to separate the gains from sequential recovery and local correction.
Both sequential variants use the same candidate selection, quadratic
initialization, amplitude refitting, and physical refinement.
Adding learned local correction reduces range, angle, and normalized
localization errors at every task weight on the development set
(Fig.~\ref{fig:receiver_contribution}).

On the independent test set, the mean normalized
localization error is 1.0899 for baseline DSP,
0.1185 for sequential recovery without local
correction, and 0.1041 with local correction.
The substantial reduction from baseline DSP to
sequential recovery demonstrates the importance
of residual-based target selection and joint
physical refinement. Learned local correction
provides an additional 12.2\% reduction relative
to the same sequential receiver without the CNN,
with a 95\% confidence interval of [5.8\%, 19.0\%].
With both the transmitted waveforms and the UE receiver unchanged across these comparisons, the observed improvements are attributable to sensing receiver processing.

\Needspace{3\baselineskip}
\subsection{Waveform Structure and Correlation Diagnostics}
\label{sec:exp_waveform_analysis}

Fig.~\ref{fig:waveform_analysis}
compares a realized proposed waveform with
the original LFM reference.
The generated pulse retains a distinct
zero-delay autocorrelation peak but exhibits
modified sidelobe and ambiguity characteristics,
including higher sidelobes over parts of
the delay range.
These observations show that the LFM reference
provides structured information for waveform
construction without necessarily remaining
a separable additive component; accordingly,
the BS performs coherent sensing using the
realized transmit pulse.
The displayed aperiodic correlations describe
one realization, whereas localization uses the
complete array response with circular blocks.

\Needspace{4\baselineskip}
\section{Conclusion}
\label{sec:conclusion}

This work studied task-oriented ISAC waveform design for image
reconstruction and range--angle localization, treating the
interaction between image features and a probing reference as a
learnable design variable.
The proposed nonlinear construction adapts this interaction
across temporal scales and frequency bands, while each receiver
uses the information available at its terminal.
With a shared fixed UE receiver and baseline sensing DSP, independent tests showed simultaneous gains in image transmission and localization over each linear control at ten of eleven task weights. With the proposed waveforms fixed, sequential physical
recovery accounted for most of the further localization
improvement, and learned local correction provided an
additional gain.
These results support two complementary choices:
adapting source interaction during synthesis
and exploiting the realized waveform in
coordinate refinement.

\IEEEtriggeratref{0}
\bibliographystyle{IEEEtran}
\bibliography{reference}
\end{document}